\documentclass[onecolumn,journal,romanappendices]{IEEEtran}
\usepackage{amsmath}
\usepackage{amssymb}
\usepackage{amsthm} 
\usepackage{algorithmic}
\usepackage{algorithm}
\usepackage{array}
\usepackage{mathrsfs}
\usepackage[caption=false,font=normalsize,labelfont=sf,textfont=sf]{subfig}
\usepackage{textcomp}
\usepackage{stfloats}
\usepackage{multirow}
\usepackage{url}
\usepackage{mathtools}
\usepackage{verbatim}
\usepackage{graphicx}
\usepackage{cite} 
\usepackage[bb=boondox]{mathalfa}
\usepackage{braket}
\usepackage{enumitem}
\usepackage{cuted} 
\newtheorem{theorem}{Theorem}[section]
\newtheorem{lemma}[theorem]{Lemma}
\newtheorem{proposition}[theorem]{Proposition}
\newtheorem{corollary}[theorem]{Corollary}

\makeatletter
\providecommand*{\boxast}{%
	\mathbin{
		\mathpalette\@boxit{*}%
	}%
}
\newcommand*{\@boxit}[2]{%
	\sbox0{$\m@th#1\Box$}%
	\ifx#1\displaystyle \ht0=\dimexpr\ht0+.05ex\relax \fi
	\ifx#1\textstyle \ht0=\dimexpr\ht0+.05ex\relax \fi
	\ifx#1\scriptstyle \ht0=\dimexpr\ht0+.04ex\relax \fi
	\ifx#1\scriptscriptstyle \ht0=\dimexpr\ht0+.065ex\relax \fi
	\sbox2{$#1\vcenter{}$}
	\rlap{%
		\hbox to \wd0{%
			\hfill
			\raisebox{%
				\dimexpr.5\dimexpr\ht0+\dp0\relax-\ht2\relax
			}{$\m@th#1#2$}%
			\hfill
		}%
	}%
	\Box
}
\makeatother
\begin{document}
	
	\title{The Capacity of CSS and Stabilizer Codes over Pauli Channels}
	\author{Jiaxin Lyu, Guanghui He, ~\IEEEmembership{Member,~IEEE}}

\markboth{Lyu and He: The Capacity of CSS and
	Stabilizer Codes over Pauli Channels}
{Lyu and He: The Capacity of CSS and
	Stabilizer Codes over Pauli Channels}


\maketitle

\begin{abstract}
 We establish exact single-letter capacity formulas for Calderbank–Shor–Steane (CSS) and stabilizer codes over memoryless qubit Pauli channels in explicit low-noise regions. We first derive a unified regularized capacity characterization for both code classes, expressing the net coherent-information gain over the block hashing quantity as the difference between two classical entropy quantities. Exploiting a duality between uniform noise on a linear subspace and uniform noise on its symplectic orthogonal complement, we develop a single-letter criterion based on a convolution norm comparison and a Shannon entropy comparison. By tensorizing the two comparisons, we bound the two entropy quantities from opposite sides by a common expected subspace-intersection dimension, thereby establishing hashing optimality for both code classes. For independent bit and phase errors with probabilities \(a\) and \(b\), respectively, we obtain an explicit single-letter condition under which both capacities equal \(1-h(a)-h(b)\), where \(h\) denotes the binary entropy function in bits. In particular, for \(a=b=t\), this equality holds for every \(0\le t\le t_\star\), where \(t_\star\approx0.08539416\). For the depolarizing channel with total nonidentity error probability \(p\), we prove that both capacities equal \(1-h(p)-p\log_2 3\) for every \(0\le p\le p_\star\), where \(p_\star\approx0.14639457\). We further completely characterize the feasibility of the single-letter criterion for independent bit and phase errors and show that \(p_\star\) is the largest depolarizing error probability for which the criterion can be satisfied.
\end{abstract}

\section{Introduction}
The quantum capacity of a memoryless quantum channel is given by the regularized maximum of its coherent information\cite{Lloyd1997,Devetak2005}.  Evaluating this expression remains a longstanding open problem, even for the qubit depolarizing channel. For a qubit Pauli channel \(\mathcal N_P\) with error distribution \(P\), the hashing bound \([1-H(P)]_+\) provides a well-known lower bound on its quantum capacity \cite{BennettDiVincenzoSmolinWootters1996}, where \(H(P)\) denotes the Shannon entropy in bits and \([x]_+=\max\{x,0\}\). However, the degenerate quantum codes constructed in \cite{DiVincenzoShorSmolin1998,SmithSmolin2007,FernWhaley2008} establish that the hashing bound is not tight in general. More recently, improved lower bounds on the positive-capacity thresholds of Pauli channels have been obtained by exploiting symmetries of input states across multiple channel uses \cite{AgarwalEtAl2026}. On the converse side, upper bounds on quantum capacity have been established via approximate degradability \cite{SutterEtAl2017} and degradable channel extensions \cite{FanizzaKianvashGiovannetti2020}. In particular, Leditzky, Leung, and Smith \cite{LeditzkyLeungSmith2018} showed that, in the low-noise regime, quantum capacity agrees with the single-letter coherent information to leading orders in the channel's distance from the identity channel. Despite these advances, whether the hashing bound is tight for the depolarizing channel at all sufficiently small error probabilities remains an open problem.

Stabilizer codes \cite{CalderbankRainsShorSloane1998} constitute a fundamental class of quantum error-correcting codes and provide the algebraic foundation for many schemes for fault-tolerant quantum computation \cite{Gottesman1998}. Of particular importance are Calderbank–Shor–Steane (CSS) codes \cite{CalderbankShor1996,Steane1996}, whose stabilizer generators can be chosen to be either purely \(X\)-type or purely \(Z\)-type. This structure enables the use of classical coding-theoretic techniques in both code construction and decoding. Many prominent quantum code families, including surface codes \cite{Kitaev2003} and a wide range of quantum low-density parity-check (qLDPC) codes, possess this structure. The construction of asymptotically good qLDPC codes \cite{PanteleevKalachev2022,LeverrierZemor2022} has established that sparse stabilizer checks are compatible with constant rate and linear minimum distance. Recent fault-tolerant quantum memory protocols based on high-rate qLDPC codes \cite{BravyiEtAl2024} have further demonstrated the potential of these codes to substantially reduce the physical-qubit overhead of quantum error correction. The performance of qLDPC codes over the depolarizing channel has been studied extensively in the code-capacity setting \cite{PanteleevKalachev2021}. The hashing bound provides a natural benchmark in this setting, and recent numerical results in \cite{KomotoKasai2025,Kasai2026} indicate that efficiently decodable qLDPC codes can approach this bound.

In view of the importance of these algebraic code classes, we study the capacities of CSS and stabilizer codes over memoryless qubit Pauli channels, denoted by \(C_{\mathrm{CSS}}(P)\) and \(C_{\mathrm{stab}}(P)\), respectively. We consider the unassisted setting,\,requiring\,the\,code\,space to be the full joint eigenspace of the corresponding stabilizer generators, with no further restrictions on the encoding isometry, stabilizer check weights, or recovery map. Determining these capacities thus isolates the effect of the algebraic constraints\,on\,the achievable rates. A natural question is whether the hashing bound characterizes the exact capacities of these two code classes in the low-noise regime or whether degeneracy enables higher achievable rates.

The achievable rates of algebraic quantum codes have been extensively studied. Hamada \cite{Hamada2002,Hamada2005} established lower bounds on quantum capacity using symplectic stabilizer codes and characterized the capacity of stabilizer codes over Pauli channels in terms of the regularized maximum of coherent information over maximally mixed code states. For CSS codes, Lo \cite{Lo2001}\,\,developed a hashing procedure that exploits correlations between bit and phase errors through successive decoding. Niwa and Lee \cite{NiwaLee2025} related the coherent information of CSS codes under Pauli noise to classical statistical-mechanical models. More recently, Kann \textit{et al.} \cite{KannEtAl2026} investigated the use of stabilizer codes as inner codes to improve achievable hashing rates, while Tomamichel \cite{Tomamichel2026} established a strong converse for stabilizer codes over Pauli channels. Evaluating the regularized capacity expression, however, remains a separate challenge. In particular, when \(H(P)\le1\), establishing hashing optimality requires showing that, at every blocklength \(n\), the coherent information of any maximally mixed stabilizer-code state does not exceed the block hashing quantity \(n[1-H(P)]\).

In this paper, we develop a single-letter approach to establishing hashing optimality simultaneously for CSS and stabilizer codes. This approach yields exact capacity formulas in explicit low-noise regions for two important families of Pauli channels. Here, we first state simplified versions of our main capacity results. For independent bit and phase errors with probabilities \(a\) and \(b\), respectively, we derive a single-letter sufficient condition under which both capacities are equal to the hashing bound \(1-h(a)-h(b)\), where \(h(t)=-t\log t-(1-t)\log(1-t)\) denotes the binary entropy function, with logarithms to base two. In the symmetric case \(a=b=t\), this condition yields the following result.
\begin{theorem}[Symmetric independent bit and phase errors]
	Let \(P_{t,t}\) denote the Pauli error distribution with independent bit and phase errors, each occurring with probability \(t\). Then
	\[
	C_{\mathrm{CSS}}(P_{t,t})
	=C_{\mathrm{stab}}(P_{t,t})
	=1-2h(t)
	\] 
	for every \(0\le t\le t_\star\), where \(t_\star\) is characterized in Section V and satisfies  \(t_\star\approx0.08539416\).
\end{theorem}
For the depolarizing channel, we establish the following exact capacity result.
\begin{theorem}[Depolarizing channel]
 Let \(P_p=(1-p,p/3,p/3,p/3)\) denote the Pauli error distribution of the depolarizing channel, where \(p\) is the total probability of a nonidentity Pauli error. Then
\[ 
	C_{\mathrm{CSS}}(P_p) =C_{\mathrm{stab}}(P_p)  =1-h(p)-p\log3 
\] 
for every \(0\le p\le p_\star\), where \(p_\star\) is characterized in Section VI and satisfies \(p_\star\approx0.14639457\).
\end{theorem}
The above results establish exact capacity equalities on nontrivial noise intervals, rather than asymptotic approximations as the noise vanishes. In the stated regions, neither CSS nor stabilizer codes can achieve a rate above the hashing bound. Since the converse holds for the entire class of stabilizer codes, it also gives an upper bound on the rates attainable by more structured subclasses, including qLDPC codes, under the same memoryless Pauli noise model. 

To establish these results, we first derive a unified regularized capacity characterization for CSS and stabilizer codes, extending the stabilizer-code formula of \cite{Hamada2005} to the CSS class. We express the coherent information of the maximally mixed code state \(\pi_S\) associated with a stabilizer space \(S\) of blocklength \(n\) as 
\[ 
	I_c(\pi_S,\mathcal N_P^{\otimes n}) =n[1-H(P)] +K_P(S)-D_P(S), 
\] 
where \(K_P(S)\) and \(D_P(S)\) are two classical entropy quantities, termed the \textit{error ambiguity} and the \textit{syndrome entropy deficit}, respectively. The former quantifies the uncertainty of the physical error given its equivalence class modulo \(S\), while the latter quantifies the deviation of the syndrome entropy from its maximum possible value. If \(H(P)\le1\), then establishing hashing optimality   reduces to proving that \(K_P(S)\le D_P(S)\) for every admissible stabilizer space \(S\) at every blocklength. 

Let \(G=\mathbb F_2^2\) denote the single-qubit Pauli label space. The central observation underlying our approach is that, given any linear subspaces \(S,V\le G^n\), the error ambiguity of \(S\) under uniform noise on \(V\) and the syndrome entropy deficit of \(S\) under uniform noise on the symplectic orthogonal complement \(V^\perp\) both equal the intersection dimension \(\dim(S\cap V)\). This motivates bounding \(K_P(S)\) and \(D_P(S)\) from opposite sides by a common expected intersection dimension. Specifically, we establish a single-letter criterion consisting of a convolution norm comparison and a Shannon entropy comparison on \(G\), both involving the same random subspace \(W\le G\). By tensorizing these comparisons, we obtain
\[
K_P(S)
\le\mathbb E[\dim(S\cap W^{(n)})]
\le D_P(S)
\] 
for every \(n\ge1\) and every linear subspace \(S\le G^n\), not necessarily a stabilizer space, where \(W^{(n)}\) denotes the Cartesian product of \(n\) independent copies of \(W\). Moreover, whenever the criterion holds and \(H(P)<1\), we show that \(K_P(S)<D_P(S)\) for every nonzero subspace \(S\). Thus, at every blocklength, the maximally mixed state on the entire input space is the unique maximizer of coherent information among maximally mixed stabilizer-code states. 

We further derive necessary conditions for the single-letter criterion, an exact characterization of the norm comparison\,at\,order two, and a monotonicity property of hashing optimality under convolution. For independent bit and phase errors, we establish sharp binary entropy and norm comparisons and show that the feasibility of the criterion is equivalent to the existence of a common comparison order satisfying two scalar inequalities involving the binary Rényi entropy and a binary affinity. For the depolarizing channel, we establish both single-letter comparisons at \(p=p_\star\) and invoke convolution monotonicity to extend the capacity equality to the entire interval \([0,p_\star]\). We also show that \(p_\star\) is the largest depolarizing error probability at which the criterion is feasible. These feasibility characterizations delineate the scope of the criterion itself, without ruling out hashing optimality outside the established regions.

The remainder of this paper is organized as follows. Section II introduces notation and preliminaries. Section III formulates the coding problem and establishes the entropic characterization of the two capacities. Section IV develops the single-letter criterion for hashing optimality and its associated properties. Sections V and VI establish the exact capacity results for independent bit and phase errors and for the depolarizing channel, respectively. Section VII concludes the paper and discusses directions for future research. Proofs of several auxiliary results are deferred to the appendices.

\section{Notation  and Preliminaries}
Throughout this paper, \(\log\) denotes the logarithm to base \(2\), and \(\ln\) denotes the natural logarithm. For \(x\in\mathbb R\),  we set\,\,\([x]_+\coloneqq\max\{x,0\}\). For a finite set \(\mathcal A\), denote its cardinality by \(|\mathcal A|\) and the set of probability distributions on \(\mathcal A\) by \(\mathcal P(\mathcal A)\). For a subset \(D\subseteq\mathcal A\), let \(\mathbf1_D\) denote its indicator function. If \(D\ne\varnothing\), denote by \(u_D=|D|^{-1}\mathbf1_D\) the uniform distribution on \(D\). For \(x\in\mathcal A\), let \(\delta_x\coloneqq\mathbf1_{\{x\}}\) denote the point mass at \(x\).

Let \(\mathbb F_2\) denote the binary field and set \(G\coloneqq\mathbb F_2^2\). We identify \(G^n\) with \(\mathbb F_2^n\times\mathbb F_2^n\). The binary dot product is given by 
\[a\cdot b=\sum_{j=1}^n a_jb_j,\]
 with all operations over \(\mathbb F_2\). For \(e=(a,b)\) and \(e'=(a',b')\) in \(G^n\), define the symplectic form
\[
[e,e']\coloneqq a\cdot b'+b\cdot a'.
\] 
We write \(U\le V\) to indicate that \(U\) is a linear subspace of \(V\). For a subspace \(S\le G^n\), its symplectic orthogonal complement\,\,is
\[
S^\perp\coloneqq
\{e\in G^n:[e,s]=0\ \forall s\in S\}.
\] 
For a   linear subspace \(C\le\mathbb F_2^n\), the notation \(C^\perp\) instead denotes its orthogonal complement with respect to the dot product. All dimensions of binary linear spaces are taken over \(\mathbb F_2\), so that \(|U|=2^{\dim U}\) for every such space \(U\).

For a random variable \(X\) with probability distribution \(P\), we write \(X\sim P\). For \(P\in\mathcal P(\mathcal A)\), its \(n\)-fold product distribution is denoted by \(P^{\otimes n}\). For functions \(f,g:\mathcal A\to\mathbb R\) on a finite abelian group \(\mathcal A\), their convolution is defined by
\[
(f*g)(e)\coloneqq
\sum_{x\in\mathcal A}f(e-x)g(x).
\] 
In particular, if \(X\sim P\) and \(Y\sim Q\) are independent random variables on \(\mathcal A\), then \(X+Y\sim P*Q\). For a subgroup \(U\le\mathcal A\), let \(\mathcal A/U=\{e+U:e\in \mathcal{A}\}\) denote the quotient group. For a function \(f:\mathcal A\to\mathbb R\), define the quotient-sum operator \(\Pi_U\) by
\[
(\Pi_Uf)(e+U)
\coloneqq\sum_{x\in U}f(e+x).
\]
Thus, \(\Pi_Uf\) is a real-valued function on \(\mathcal A/U\). If \(X\sim P\), then \(\Pi_UP\) is the distribution of the coset-valued random variable \(X+U\). Moreover, \(P*u_U\) is uniform within each coset of \(U\), with coset distribution \(\Pi_UP\). 
For a real-valued function \(f\) on a finite set \(\mathcal A\) and \(1\le\beta<\infty\), define 
\[
\|f\|_\beta
\coloneqq
\left(\sum_{x\in\mathcal A}|f(x)|^\beta\right)^{1/\beta}.
\] 
All norms of functions are taken with respect to counting measure on their corresponding domains. Powers of nonnegative functions and probability distributions are taken entrywise, i.e., \(f^\alpha(x)=f(x)^\alpha\) for \(\alpha>0\).

For a probability distribution \(P\in\mathcal P(\mathcal A)\), its Shannon entropy is defined by
\[
H(P)\coloneqq
-\sum_{x\in\mathcal A}P(x)\log P(x),
\] 
with the convention \(0\log0=0\). For \(X\sim P\), we also write \(H(X)=H(P)\). The conditional entropy and mutual information of finite-valued random variables \(X,Y\) are defined by
\[
\begin{aligned}
	H(X\mid Y)
	&\coloneqq H(X,Y)-H(Y),\\
	I(X;Y)
	&\coloneqq H(X)+H(Y)-H(X,Y),
\end{aligned}
\] 
respectively. For \(0<\alpha<1\), the Rényi entropy of order \(\alpha\) is defined by
\[
H_\alpha(P)
\coloneqq
\frac{1}{1-\alpha}
\log\sum_{x\in\mathcal A}P(x)^\alpha.
\]
The Rényi entropy is nonincreasing in its order and satisfies \(\lim_{\alpha\uparrow1}H_\alpha(P)=H(P)\). In particular, for \(0<\alpha<1\),
\[
H_\alpha(P)\ge H(P),
\] 
with equality if and only if the distribution \(P\) is uniform on its support.
Let \(B_t=(1-t,t)\) denote the Bernoulli distribution on \(\mathbb F_2\) with parameter \(t\in[0,1]\). Its entropy is given by the binary entropy function
\[
h(t)\coloneqq H(B_t)
=-t\log t-(1-t)\log(1-t).
\]

Let \(\mathcal H\) be a finite-dimensional complex Hilbert space and \(\mathcal B(\mathcal H)\) the space of linear operators on \(\mathcal H\). We denote the identity operator on \(\mathcal H\) by \(I_{\mathcal H}\), the adjoint of an operator \(A\) by \(A^\dagger\), and the orthogonal projector onto a subspace \(\mathcal C\subseteq\mathcal H\) by \(\operatorname{proj}_{\mathcal C}\).\,\,For Hermitian operators \(A\) and \(B\), we write \(A\le B\) if \(B-A\) is positive semidefinite. For \(n\ge0\), let \(\mathcal H_n\!\coloneqq\!(\mathbb C^2)^{\otimes n}\) denote the Hilbert space of \(n\) qubits, with \(\mathcal H_0=\mathbb C\). A quantum state on \(\mathcal H\) is represented by a density operator \(\rho\in\mathcal B(\mathcal H)\), satisfying \(\rho\ge0\) and \(\operatorname{Tr}\rho=1\). Its von Neumann entropy is
\[
H(\rho)\coloneqq-\operatorname{Tr}(\rho\log\rho).
\] 
Note that \(H(\rho)\) equals the Shannon entropy of the eigenvalue distribution of \(\rho\). For a composite system \(AB\), we write\,\,\(\rho_A=\operatorname{Tr}_B(\rho_{AB})\) for the reduced state on \(A\), where \(\operatorname{Tr}_B\) denotes the partial trace over \(B\). A quantum channel is a completely positive and trace-preserving (CPTP) linear map between operator spaces. For an input state \(\rho\) and a quantum channel \(\mathcal N\), the coherent information\cite{SchumacherNielsen1996} is defined by
\[
I_c(\rho,\mathcal N)
\coloneqq
H(\mathcal N(\rho))
-
H\big((\operatorname{id}_R\otimes\mathcal N)(\psi_\rho)\big),
\] 
where \(\psi_\rho=|\psi_\rho\rangle\langle\psi_\rho|\) is an arbitrary purification of \(\rho\) on the reference–input system, satisfying \(\operatorname{Tr}_R(\psi_\rho)=\rho\), and \(\operatorname{id}_R\) denotes the identity channel on the reference system \(R\). Given a quantum channel \(\mathcal N:\mathcal B(\mathcal H_A)\to\mathcal B(\mathcal H_B)\), let \(V:\mathcal H_A\to\mathcal H_B\otimes\mathcal H_E\) be a Stinespring isometry satisfying \(\mathcal N(\rho)=\operatorname{Tr}_E(V\rho V^\dagger)\). The corresponding complementary channel is given by
\[
\mathcal N^c(\rho)
\coloneqq\operatorname{Tr}_B(V\rho V^\dagger).
\] 
The channel \(\mathcal N\) is said to be antidegradable\cite{Cubitt2008Degradable} if there exists a CPTP map \(\mathcal D:\mathcal B(\mathcal H_E)\to\mathcal B(\mathcal H_B)\) such that \(\mathcal N=\mathcal D\circ\mathcal N^c\). A bipartite state \(\rho_{AB}\) is said to admit a symmetric extension on \(B\) if there exists a state \(\rho_{ABB'}\), with \(B'\cong B\), that is invariant under interchange of \(B\) and \(B'\) and satisfies \(\operatorname{Tr}_{B'}(\rho_{ABB'})=\rho_{AB}\).

\section{Channel model and code capacities}
  A memoryless qubit Pauli channel \(\mathcal N_P:\mathcal B(\mathcal H_1)\to\mathcal B(\mathcal H_1)\) is given by 
\begin{equation}
\mathcal N_P(\rho)
=
p_I\rho+p_XX\rho X+p_YY\rho Y+p_ZZ\rho Z,\label{eq:qubit_Pauli_channel}
\end{equation}
where \(I,X,Y,Z\) are the single-qubit Pauli operators and \(P=(p_I,p_X,p_Y,p_Z)\) is a probability distribution. For each \(e=(a,b)\in G\), associate the Pauli operator \(\sigma_e=\mathrm i^{ab}X^aZ^b\).
By this correspondence, we can regard \(P\) as a probability distribution on \(G\). For \(e=(a,b)\in G^n\), set \(\sigma_e=\bigotimes_{j=1}^n\sigma_{(a_j,b_j)}\). The \(n\)-fold memoryless extension of \eqref{eq:qubit_Pauli_channel} is thus given by
\[
\mathcal N_P^{\otimes n}(\rho)
=
\sum_{e\in G^n}
P^{\otimes n}(e)\sigma_e\rho\sigma_e^\dagger. 
\] 
Up to a global phase, multiplication of Pauli operators corresponds to addition in \(G^n\). The  commutation relations are characterized by the symplectic form:
\[
\sigma_e\sigma_{e'}
=(-1)^{[e,e']}\sigma_{e'}\sigma_e,
\qquad e,e'\in G^n.
\] 
For a linear subspace \(S\le G^n\), recall that its symplectic orthogonal complement is given by
\[
S^\perp
=
\{e\in G^n:[e,s]=0\ \forall s\in S\}. 
\] 
A subspace \(S\le G^n\) is called a \textit{stabilizer space} if \(S \subseteq  S^\perp\). Fix a basis \(s_1,\ldots,s_r\) of \(S\), where \(r=\dim S\). The corresponding   Pauli operators \(\sigma_{s_1},\ldots,\sigma_{s_r}\) commute, and the associated stabilizer code is their joint \(+1\)-eigenspace
\[
\mathcal C_S
=
\left\{
|\psi\rangle\in\mathcal H_n:
\sigma_{s_j}|\psi\rangle=|\psi\rangle,\
1\le j\le r
\right\}. 
\] 
Different choices of the basis and generator eigenvalues yield Pauli-equivalent code spaces. Due to the Pauli covariance of \(\mathcal N_P^{\otimes n}\), these choices do not affect the optimal entanglement fidelity or coherent information.  We thus suppress their dependence in the notation \(\mathcal C_S\).
Throughout, a stabilizer code refers to the entire eigenspace \(\mathcal C_S\)\cite{CalderbankRainsShorSloane1998}. The orthogonal projector onto \(\mathcal C_S\) is
\[
\operatorname{proj}_{\mathcal C_S}
=2^{-r}\prod_{j=1}^r\bigl(I^{\otimes n}+\sigma_{s_j}\bigr).
\]
Since \(s_1,\ldots,s_r\) are linearly independent, only the identity term contributes to the trace. Thus \(\dim_{\mathbb C}\mathcal C_S=2^{n-r}\), and the code encodes \(k=n-r\) logical qubits. A Calderbank–Shor–Steane (CSS) code\cite{CalderbankShor1996,Steane1996} is a stabilizer code whose stabilizer space has the form
\[
S=C_X\times C_Z,
\qquad
C_X\subseteq C_Z^\perp, 
\] 
where \(C_X,C_Z\le\mathbb F_2^n\) are binary linear subspaces and \(\perp\) denotes orthogonality with respect to the   dot product. The subspaces \(C_X\) and \(C_Z\) specify the \(X\)-type and \(Z\)-type stabilizer generators, respectively. In this case,
\[
S^\perp=C_Z^\perp\times C_X^\perp,
\qquad
k=n-\dim C_X-\dim C_Z.
\]
Let \(E\sim P^{\otimes n}\) denote the random error label in \(G^n\). For a stabilizer space \(S\), errors whose labels belong to the same coset of \(S\) act identically on \(\mathcal C_S\) up to a global phase, whereas distinct cosets of \(S^\perp\) correspond to distinct syndromes. We then identify the error equivalence class with \(E+S\) and the syndrome with \(T=E+S^\perp\).
For each \(t\in G^n/S^\perp\), fix a representative \(e_t\in t\) and define the residual logical error label by
\[
L=(E-e_T)+S\in S^\perp/S. 
\] 
Since \(S\subseteq S^\perp\), the pair \((T,L)\) uniquely determines, and is uniquely determined by, \(E+S\). Moreover, we have \(|G^n/S^\perp|=2^{n-k}\) and \(|S^\perp/S|=4^k\).
Since \(E+S^\perp\) is determined by \(E+S\), the bijection between \(E+S\) and \((T,L)\) gives
\[
H(L\mid T)=H(E+S)-H(E+S^\perp).
\]
In particular, \(H(L\mid T)\) is independent of the choice of syndrome representatives. For any linear subspace \(S\le G^n\), define 
\begin{equation}
K_P(S)\coloneqq H(E\mid E+S),\qquad
D_P(S) \coloneqq \dim S-H(E+S^\perp).\label{eq:K_P_D_P}
\end{equation}  
We refer to \(K_P(S)\) as the error ambiguity and \(D_P(S)\) as the syndrome entropy deficit. For a stabilizer space \(S\), \(K_P(S)\)\,measures the residual uncertainty about the physical error given its equivalence class, whereas \(D_P(S)\) measures the deficit of the syndrome entropy relative to its maximum possible value \(\dim S\). For every   subspace \(S\le G^n\), we have \(0\le K_P(S),D_P(S)\le\dim S\).

For a stabilizer code \(\mathcal C_S\) encoding \(k\) logical qubits into \(n\) physical qubits, let \(V:\mathcal H_k\to\mathcal H_n\)
be an encoding isometry\,satisfying
\[
V^\dagger V=I_{\mathcal H_k},
\qquad
\operatorname{im}V=\mathcal C_S.
\] 
The corresponding encoding channel \(\mathcal V:\mathcal B(\mathcal H_k)\to\mathcal B(\mathcal H_n)\) is given by \(\mathcal V(\rho)=V\rho V^\dagger\). The receiver applies an arbitrary CPTP recovery map \(\mathcal R:\mathcal B(\mathcal H_n)\to\mathcal B(\mathcal H_k)\), yielding the effective logical channel \(\mathcal R\circ\mathcal N_P^{\otimes n}\circ\mathcal V\).
Let \(R\) be a reference system with Hilbert space \(\mathcal H_R\cong\mathcal H_k\), and define the maximally entangled state
\[
|\Phi_k\rangle
=
2^{-k/2}
\sum_{j=0}^{2^k-1}|j\rangle_R\otimes|j\rangle,
\qquad
\Phi_k=|\Phi_k\rangle\langle\Phi_k|.
\] 
The transmission performance is measured by the entanglement fidelity
\[ 
	F_e(V,\mathcal R;P)\coloneqq\operatorname{Tr}\left[
	\Phi_k
	\big(
	\operatorname{id}_R\otimes
	(\mathcal R\circ\mathcal N_P^{\otimes n}\circ\mathcal V)
	\big)(\Phi_k)
	\right] ,
\]
where \(\operatorname{id}_R\) denotes the identity channel on \(R\). The reference system is inaccessible to both  the sender and the receiver. Local ancillary systems are allowed, but preshared entanglement, feedback, and auxiliary communication channels are not permitted. 

For each \(n\ge1\), denote the families of stabilizer and CSS spaces by
\[ 
	\mathcal S_{\mathrm{stab}}(n)
	 \coloneqq\{S\le G^n:S\subseteq S^\perp\},\qquad
	\mathcal S_{\mathrm{CSS}}(n)
	 \coloneqq\{C_X\times C_Z:
	C_X,C_Z\le\mathbb F_2^n,\ 
	C_X\subseteq C_Z^\perp\},
\] 
respectively. For \(\mathcal K\in\{\mathrm{CSS},\mathrm{stab}\}\), a rate \(R_0\ge0\) is said to be \textit{achievable} within the code class \(\mathcal K\) if there exists a sequence\,\,of spaces \(S_n\in\mathcal S_{\mathcal K}(n)\), with encoding isometries \(V_n\) onto \(\mathcal C_{S_n}\) and CPTP recovery maps \(\mathcal R_n\), such that
\[
\liminf_{n\to\infty}
\frac{n-\dim S_n}{n}\ge R_0,\qquad
\lim_{n\to\infty}F_e(V_n,\mathcal R_n;P)=1.
\]
The capacity of the code class \(\mathcal K\) over \(\mathcal N_P\) is defined by
\[
C_{\mathcal K}(P)
=
\sup\{R_0\ge0:R_0
\text{ is achievable within  }\mathcal K\}. 
\] 
The zero rate is achievable by encoding no logical qubits. Since \(\mathcal S_{\mathrm{CSS}}(n)\subseteq\mathcal S_{\mathrm{stab}}(n)\), we have \(0\le C_{\mathrm{CSS}}(P)
\le C_{\mathrm{stab}}(P)\le1\).  For a stabilizer space \(S\) with \(k=n-\dim S\), denote by
\[\pi_S\coloneqq 2^{-k}\operatorname{proj}_{\mathcal C_S}\]
the maximally mixed state on \(\mathcal C_S\). The optimality of syndrome-based maximum a posteriori (MAP)
recovery for stabilizer codes over Pauli channels is known
\cite[Th. 3]{FletcherShorWin2008}; see also
\cite[Prop. 3.1]{Tomamichel2026} for the exact optimal fidelity. The following proposition\,\,restates this formula,
recalls the coherent-information identity of
\cite[Lemma 4]{Hamada2005}, and expresses the latter in terms
of \(K_P(S)\) and \(D_P(S)\).
\begin{proposition}
For every stabilizer space \(S\le G^n\) and every encoding isometry \(V\) onto \(\mathcal C_S\), the maximum entanglement fidelity over all CPTP recovery maps is given by
\begin{equation}
\begin{aligned}
	F_e^\star(S;P)
	&\coloneqq\max_{\mathcal R}F_e(V,\mathcal R;P)\\
	&=\sum_{t\in G^n/S^\perp}
	\max_{\ell\in S^\perp/S}
	\Pr(T=t,L=\ell).
\end{aligned}
\label{3}
\end{equation} 
The coherent information of \(\pi_S\) through \(\mathcal N_P^{\otimes n}\) is given by  
\begin{equation}
\begin{aligned}
	I_c(\pi_S,\mathcal N_P^{\otimes n})
	&=k-H(L\mid T)\\
	&=n[1-H(P)]+K_P(S)-D_P(S).
\end{aligned}
\label{4}
\end{equation}  
\end{proposition}
\begin{proof}
See Appendix I.
\end{proof}
\eqref{4} provides a natural information-theoretic interpretation of \(K_P(S)\) and \(D_P(S)\): the net coherent-information gain over the block hashing quantity \(n[1-H(P)]\) is precisely \(K_P(S)-D_P(S)\). The following theorem characterizes the capacities of both code classes in terms of these quantities.
\begin{theorem}
For every Pauli distribution \(P\) and \(\mathcal K\in\{\mathrm{CSS},\mathrm{stab}\}\),
\begin{equation}
\begin{aligned}
	C_{\mathcal K}(P)
	&=\sup_{n\ge1}\frac1n
	\max_{S\in\mathcal S_{\mathcal K}(n)}
	I_c(\pi_S,\mathcal N_P^{\otimes n})\\
	&=\lim_{n\to\infty}\frac1n
	\max_{S\in\mathcal S_{\mathcal K}(n)}
	I_c(\pi_S,\mathcal N_P^{\otimes n}).
\end{aligned}
\label{5}
\end{equation} 
Consequently, by \eqref{4},
\begin{equation} 
	C_{\mathcal K}(P)
	= 1-H(P) +\sup_{n\ge1}\frac1n
	\max_{S\in\mathcal S_{\mathcal K}(n)}
	[K_P(S)-D_P(S)]. 
\label{6}
\end{equation}
\end{theorem}
\begin{proof}
The stabilizer case of \eqref{5} was established by Hamada\cite{Hamada2005}. Here, we give a unified proof for both code classes. 
\subsubsection{Converse} Let \(R_0\) be an achievable rate within the code class \(\mathcal K\). By definition, there exists a sequence of codes specified by \(S_n\in\mathcal S_{\mathcal K}(n)\), with \(k_n=n-\dim S_n\), such that
\[
\liminf_{n\to\infty}\frac{k_n}{n}\ge R_0,
\qquad
\varepsilon_n\coloneqq1-F_e^\star(S_n;P)\to0.
\] 
Let \(T_n\) and \(L_n\) be the corresponding syndrome and residual logical error label, respectively. By \eqref{3}, \(\varepsilon_n\) is the error probability of optimal coset-MAP decoding of \(L_n\) given \(T_n\). Since \(L_n\) takes values in \(S_n^\perp/S_n\)  whose cardinality is \(4^{k_n}\), by Fano's inequality,  
\[ 
	H(L_n\mid T_n) \le h(\varepsilon_n)+\varepsilon_n\log(4^{k_n}) \le1+2k_n\varepsilon_n. 
\] 
Combining this with \eqref{4} and using \(k_n\le n\), we obtain
\[
\begin{aligned}
	\frac{k_n}{n}
	&=\frac{I_c(\pi_{S_n},\mathcal N_P^{\otimes n})
		+H(L_n\mid T_n)}{n}\\
	&\le\frac1n I_c(\pi_{S_n},\mathcal N_P^{\otimes n})
	+\frac1n+2\varepsilon_n.
\end{aligned}
\] 
Therefore, letting \(n\to\infty\), we obtain
\[
\begin{aligned}
	R_0
	&\le\liminf_{n\to\infty}\frac{k_n}{n}\\
	&\le\liminf_{n\to\infty}
	\frac1n I_c(\pi_{S_n},\mathcal N_P^{\otimes n})\\
	&\le\sup_{n\ge1}\frac1n
	\max_{S\in\mathcal S_{\mathcal K}(n)}
	I_c(\pi_S,\mathcal N_P^{\otimes n}).
\end{aligned}
\] 
Taking the supremum over all achievable rates \(R_0\) establishes the converse.
\subsubsection{Achievability} Fix \(n\ge1\) and \(S\in\mathcal S_{\mathcal K}(n)\), with \(k=n-\dim S\). By \eqref{4}, it suffices to show that every nonnegative rate strictly below \(\frac1n[k-H(L\mid T)]\) is achievable whenever \(k>H(L\mid T)\). Choose a symplectic basis of \(S^\perp/S\) to identify the residual logical error label \(L\) with \((A,B)\in\mathbb F_2^k\times\mathbb F_2^k\).
If \(S=C_X\times C_Z\) is a CSS space, the dot product induces a nondegenerate pairing between \(C_Z^\perp/C_X\) and \(C_X^\perp/C_Z\). Thus, we can choose dual bases
\[
\{a_i+C_X\}_{i=1}^k,
\qquad
\{b_i+C_Z\}_{i=1}^k
\] 
of these two quotient spaces, respectively, satisfying \(a_i\cdot b_j=\delta_{ij}\). The symplectic basis of \(S^\perp/S\) can then be chosen as
\[
\{(a_i,0)+S,\ (0,b_i)+S\}_{i=1}^k,
\] 
with pure \(X\)-type and \(Z\)-type logical Pauli representatives \(\sigma_{(a_i,0)}\) and \(\sigma_{(0,b_i)}\), respectively. Choose an encoding isometry \(V\) realizing the chosen logical basis, so that, for every \(u\in S^\perp\), \(V^\dagger\sigma_uV
=e^{\mathrm i\theta_u}\sigma_{(a,b)}\),
where \((a,b)\) is the logical label of \(u+S\) and \(e^{\mathrm i\theta_u}\) is a phase factor. Such an isometry can be constructed by choosing the joint \(+1\)-eigenstate of the logical \(Z\) representatives within \(\mathcal C_S\) and applying products of the logical \(X\) representatives to obtain the logical computational basis. Recall that \(e_t\in t\) is the fixed representative of each syndrome coset \(t\in G^n/S^\perp\). Syndrome measurement, correction, and inverse encoding are jointly described by the map
\[
\mathcal M(\tau)
=\sum_t|t\rangle\langle t|
\otimes M_t\tau M_t^\dagger,
\qquad
M_t=V^\dagger\sigma_{e_t}^\dagger,
\] 
where \(\{|t\rangle\}_t\) is an orthonormal basis of the syndrome register. Because \(M_t^\dagger M_t\) is the orthogonal projector onto the syndrome subspace \(\sigma_{e_t}\mathcal C_S\), we have \(\sum_tM_t^\dagger M_t=I_{\mathcal H_n}\),
and thus \(\mathcal M\) is CPTP. For each \(e\in G^n\), if \(e\in t\), then \(e-e_t\in S^\perp\), and hence
\[
M_t\sigma_eV
=V^\dagger\sigma_{e_t}^\dagger\sigma_eV
=e^{\mathrm i\theta_{t,e}}\sigma_{(a,b)},
\] 
where \((a,b)\) denotes the logical label of \((e-e_t)+S\). If \(e\notin t\), then \(M_t\sigma_eV=0\) by the orthogonality of distinct syndrome subspaces. Consequently, the inner code induces the flagged logical Pauli channel
\begin{equation}
(\mathcal M\circ\mathcal N_P^{\otimes n}
\circ\mathcal V)(\rho) =\sum_{t,a,b}
\Pr(T=t,A=a,B=b)
|t\rangle\langle t|
\otimes\sigma_{(a,b)}\rho\sigma_{(a,b)}^\dagger. 
\label{7}
\end{equation}
We adapt the CSS hashing strategy in\cite[Sec. 3]{Lo2001} to \(m\) independent uses of the flagged channel \eqref{7}. Fix \(\delta>0\) such that
\begin{equation}
H(A,B\mid T)+4\delta<k,
\label{8}
\end{equation}
and set
\[ 
	r_Z \coloneqq\left\lceil m[H(A\mid T)+2\delta]\right\rceil,\qquad
	r_X \coloneqq\left\lceil m[H(B\mid A,T)+2\delta]\right\rceil. 
\] 
Choose uniformly at random a pair of subspaces \(C'_X,C'_Z\le\mathbb F_2^{km}\) satisfying \(C'_X\subseteq(C'_Z)^\perp\), \(\dim C'_X=r_X\) and \(\dim C'_Z=r_Z\).
Such pairs exist for all sufficiently large \(m\), since by \eqref{8},
\[ 
	r_X+r_Z \le m[H(A,B\mid T)+4\delta]+2 \le km 
\] 
for all sufficiently large \(m\). Moreover, both \(C'_X\) and \(C'_Z\) are uniform among subspaces of their prescribed dimensions, since the number of admissible partners of either subspace depends only on its dimension. For a uniformly distributed \(r\)-dimensional subspace \(C\le\mathbb F_2^{km}\) and every nonzero \(v\in\mathbb F_2^{km}\), we have
\begin{equation}
\Pr(v\in C^\perp)
=\frac{2^{km-r}-1}{2^{km}-1}
\le2^{-r}.
\label{9}
\end{equation}
Let \((T^m,A^m,B^m)\) represent the \(m\) independent copies of \((T,A,B)\), with \(A^m,B^m\) identified with vectors in \(\mathbb F_2^{km}\). Define the conditional typical sets
\[
\begin{aligned}
	\mathcal A(t^m)&\coloneqq
	\big\{a^m\in\mathbb F_2^{km}: \Pr(A^m=a^m\mid T^m=t^m) \ge2^{-m[H(A\mid T)+\delta]}\big\},\\
	\mathcal B(a^m,t^m)&\coloneqq
	\big\{b^m\in\mathbb F_2^{km}: \Pr(B^m=b^m\mid A^m=a^m,T^m=t^m) \ge2^{-m[H(B\mid A,T)+\delta]}\big\},
\end{aligned}
\] 
for conditioning events of positive probability, and let the corresponding sets   be empty otherwise. By the law of large numbers,
\[ 
	\Pr\big(A^m\notin\mathcal A(T^m)\big) \longrightarrow 0,\qquad
	\Pr\big(B^m\notin\mathcal B(A^m,T^m)\big) \longrightarrow 0. 
\] 
Moreover, by the definitions of these sets,
\[ 
	|\mathcal A(t^m)|
	 \le2^{m[H(A\mid T)+\delta]},\qquad
	|\mathcal B(a^m,t^m)|
	 \le2^{m[H(B\mid A,T)+\delta]}. 
\] 
The outer CSS code is specified by \(S_{\mathrm{out}}=C'_X\times C'_Z\). The measured syndromes determine the cosets
\[
A^m+(C'_Z)^\perp,
\qquad
B^m+(C'_X)^\perp,
\] 
respectively. Given \(T^m\), the decoder first selects the unique element \(\widehat A^m\) of the first coset in \(\mathcal A(T^m)\). It then selects the unique element \(\widehat B^m\) of the second coset in \(\mathcal B(\widehat A^m,T^m)\). At either stage, if there is no unique candidate, the decoder declares failure and outputs a fixed logical state.
For a fixed realization \((t^m,a^m,b^m)\) of \((T^m,A^m,B^m)\), an incorrect candidate \(\widetilde a^m\in\mathcal A(t^m)\setminus\{a^m\}\) has the same syndrome as \(a^m\) if and only if \(\widetilde a^m-a^m\in(C'_Z)^\perp\).
Thus, by \eqref{9} and the union bound, the probability over the random choice of \(C'_Z\) that such a candidate exists is at most
\[
|\mathcal A(t^m)|2^{-r_Z}
\le2^{m[H(A\mid T)+\delta]-r_Z}.
\] 
Similarly, the probability that some incorrect candidate in \(\mathcal B(a^m,t^m)\) has the same syndrome as \(b^m\) is at most
\[
|\mathcal B(a^m,t^m)|2^{-r_X}
\le2^{m[H(B\mid A,T)+\delta]-r_X}.
\] 
If both error labels are recovered correctly, then applying the inverse of the estimated Pauli error followed by inverse encoding recovers the transmitted state exactly. Hence, the entanglement infidelity is at most the probability of a decoding failure or an incorrect estimate. Since, on first-stage success, the second-stage candidate set is \(\mathcal B(A^m,T^m)\), the above bounds give
\[
\begin{aligned}
	\mathbb E[1-F_e]
	&\le o(1)
	+2^{m[H(A\mid T)+\delta]-r_Z} +2^{m[H(B\mid A,T)+\delta]-r_X}\\
	&\le o(1)+2^{1-m\delta}
	\longrightarrow0,
\end{aligned}
\] 
where the expectation is over the random choice of \(C'_X,C'_Z\). Hence, there exists a sequence of outer CSS codes with vanishing entanglement infidelity. We next verify that concatenation with the inner code preserves the code class \(\mathcal K\). Let
\[
\varphi:(S^\perp)^m
\longrightarrow(S^\perp/S)^m\cong G^{km}
\] 
denote the quotient map expressed in the chosen logical coordinates. The concatenated stabilizer space is \(S_{\mathrm{cat}}\coloneqq\varphi^{-1}(S_{\mathrm{out}})\).
Since \(\varphi\) preserves the symplectic form and \(S_{\mathrm{out}}\) is isotropic, \(S_{\mathrm{cat}}\) is also isotropic. Moreover, since \(\ker\varphi=S^m\),
\[
\begin{aligned}
	\dim S_{\mathrm{cat}}
	&=\dim\ker\varphi+\dim S_{\mathrm{out}}\\
	&=m\dim S+r_X+r_Z.
\end{aligned}
\] 
The image of the concatenated encoder is contained in the joint eigenspace of the inner stabilizers and the lifted outer stabilizers, with suitable generator eigenvalues. Since \(nm-\dim S_{\mathrm{cat}}=km-r_X-r_Z\),
the dimension of this eigenspace equals that of the image of the concatenated encoder. Thus, the image is the entire joint eigenspace.  If necessary, a fixed Pauli operator maps this eigenspace onto \(\mathcal C_{S_{\mathrm{cat}}}\). By Pauli covariance, applying the corresponding inverse Pauli operator before recovery preserves the entanglement fidelity. If the inner space \(S\) is a CSS space, the chosen logical coordinates ensure that \(\varphi\) acts separately on the \(X\)- and \(Z\)-components. Since \(S_{\mathrm{out}}=C'_X\times C'_Z\), its preimage under \(\varphi\) also has this product form, so \(S_{\mathrm{cat}}\) is a CSS space. Thus, \(S_{\mathrm{cat}}\in\mathcal S_{\mathcal K}(nm)\) for either code class. The concatenated codes have vanishing entanglement infidelity and asymptotic\,\,rate
\[
\begin{aligned}
	\lim_{m\to\infty}
	\frac{nm-\dim S_{\mathrm{cat}}}{nm}
	&=\lim_{m\to\infty}
	\frac{km-r_X-r_Z}{nm}\\
	&=\frac{k-H(A,B\mid T)-4\delta}{n}\\
	&=\frac{I_c(\pi_S,\mathcal N_P^{\otimes n})
		-4\delta}{n},
\end{aligned}
\] 
where the last equality follows from \eqref{4} and \(H(A,B\mid T)=H(L\mid T)\). Any sufficiently large blocklength can be accommodated by appending fewer than \(n\) qubits in the state \(|0\rangle\), each stabilized by \(Z\), and discarding their outputs at the decoder. This does not affect the asymptotic rate or reliability. Letting \(\delta\downarrow0\), we obtain
\[
C_{\mathcal K}(P)
\ge\frac1n I_c(\pi_S,\mathcal N_P^{\otimes n}).
\] 
The above inequality also holds trivially when \(I_c(\pi_S,\mathcal N_P^{\otimes n})\le0\), by the nonnegativity of capacity. Taking the maximum over \(S\in\mathcal S_{\mathcal K}(n)\) and the supremum over \(n\ge1\), we obtain
\[
C_{\mathcal K}(P)
\ge\sup_{n\ge1}\frac1n
\max_{S\in\mathcal S_{\mathcal K}(n)}
I_c(\pi_S,\mathcal N_P^{\otimes n}),
\] 
which establishes the achievability.

Finally, set \(a_n\coloneqq
\max_{S\in\mathcal S_{\mathcal K}(n)}
I_c(\pi_S,\mathcal N_P^{\otimes n})\).
Since both code classes are closed under direct sums and coherent information is additive for product inputs over product channels, we have \(a_{n+m}\ge a_n+a_m\) for all \(n,m\ge1\). Thus, by Fekete's lemma,
\[
\lim_{n\to\infty}\frac{a_n}{n}
=\sup_{n\ge1}\frac{a_n}{n}.
\] 
This establishes \eqref{5}, and \eqref{6} follows immediately from \eqref{4}. 
\end{proof}
Taking \(S=\{0\}\) in \eqref{6} and using the nonnegativity of capacity give  the hashing lower bound\cite{BennettDiVincenzoSmolinWootters1996}
\begin{equation}
C_{\mathrm{stab}}(P)
\ge
C_{\mathrm{CSS}}(P)
\ge
[1-H(P)]_+.\label{eq:hash_opt}
\end{equation}
For \(H(P)\le1\), the hashing bound equals \(1-H(P)\). Theorem III.2 gives the following characterization of hashing optimality.
\begin{corollary} 
For \(\mathcal K\in\{\mathrm{CSS},\mathrm{stab}\}\), the equality    \(C_{\mathcal K}(P)=1-H(P)\) holds if and only if 
\begin{equation}
K_P(S)\le D_P(S)\label{11}
\end{equation}
for every \(n\ge1\) and every \(S\in\mathcal S_{\mathcal K}(n)\).
\end{corollary}
A sufficient condition for hashing optimality of both code classes is that \eqref{11} holds for every linear subspace \(S\le G^n\) and every \(n\ge1\). In Section IV, we establish single-letter sufficient conditions for \eqref{11} to hold for arbitrary linear subspaces and apply them in Sections V and VI to specific classes of Pauli channels.

Let \(Q(\mathcal N_P)\) denote the unrestricted quantum capacity of \(\mathcal N_P\). The following theorem identifies a zero-capacity region based on the antidegradability of Pauli channels.
\begin{theorem}
Let \(p_{\max}=\max_{e\in G}P(e)\). The Pauli channel \(\mathcal N_P\) is antidegradable if and only if
\begin{equation}
2\sqrt{p_{\max}}
\le\sum_{e\in G}\sqrt{P(e)},\notag
\end{equation}
or, equivalently,
\begin{equation}
\sum_{e\in G}P(e)^2
-4\sqrt{\prod_{e\in G}P(e)}
\le\frac12.\notag
\end{equation} 
Under either condition, \(C_{\mathrm{CSS}}(P)
=C_{\mathrm{stab}}(P)
=Q(\mathcal N_P)=0\).
\end{theorem}
\begin{proof}
Up to an output Pauli unitary, we may assume that \(P(0)=p_{\max}\). The first condition then follows directly from the antidegradability criterion in\cite[Th. 7]{Cubitt2008Degradable}. For the second condition, recall that \(\mathcal N_P\) is antidegradable if and only if its normalized Choi state  \(J_{RB}\coloneqq
(\operatorname{id}_R\otimes\mathcal N_P)(\Phi_1)\)
admits a symmetric extension on the output system \(B\)\cite[Lemma 5]{MyhrLutkenhaus2009}. By the\,\,symmetric-extension criterion for two-qubit states in\cite{Chen2014Symmetric}, this holds if and only if
\[
\operatorname{Tr}(J_{RB}^2)
-4\sqrt{\det J_{RB}}
\le\operatorname{Tr}(J_B^2),
\] 
where \(J_B\coloneqq \operatorname{Tr}_R(J_{RB})\). Since \(J_{RB}\) is Bell diagonal with eigenvalues \((P(e))_{e\in G}\) and \(J_B=2^{-1}I_{\mathcal H_1}\), we have
\[ 
	\operatorname{Tr}(J_{RB}^2) =\sum_{e\in G}P(e)^2,\qquad
	\det J_{RB} =\prod_{e\in G}P(e),\qquad
	\operatorname{Tr}(J_B^2) =\frac12. 
\] 
Substituting these identities yields the second condition. Finally, since antidegradable channels have zero quantum capacity\cite{Cubitt2008Degradable} and \(0\le C_{\mathrm{CSS}}(P)
\le C_{\mathrm{stab}}(P)
\le Q(\mathcal N_P)\),
all three capacities vanish under either condition. 
\end{proof}

\section{A Single-Letter Criterion for Hashing Optimality}
 Consider uniform errors on subspaces. For \(S,V\le G^n\), let \(Z_V\sim u_V\) and \(Z_{V^\perp}\sim u_{V^\perp}\). Then
\[ 
	H(Z_V\mid Z_V+S) =\dim S-H(Z_{V^\perp}+S^\perp) =\dim(S\cap V). 
\] 
Indeed, the nonempty fibers of the quotient map from \(V\) to \(G^n/S\) are cosets of \(S\cap V\), whereas the image of \(V^\perp\) in \(G^n/S^\perp\) has dimension \(\dim S-\dim(S\cap V)\). Thus, the error ambiguity associated with uniform noise on \(V\) coincides with the syndrome entropy deficit associated with uniform noise on \(V^\perp\). This suggests bounding \(K_P(S)\) and \(D_P(S)\) from opposite sides by the same expected intersection dimension.

Let \(\mathcal U=\{\{0\},G\}
\cup\{U_v:v\in G\setminus\{0\}\}\)
denote the family of all linear subspaces of \(G=\mathbb{F}_2^2\), where each line \(U_v=\{0,v\}\) satisfies \(U_v^\perp=U_v\). For a random subspace \(W\le G\), set \(W^{(n)}=W_1\times\cdots\times W_n\), where \(W_1,\ldots,W_n\) are independent copies of \(W\). The following theorem provides a single-letter criterion for hashing optimality.
 
\begin{theorem}
Suppose that there exist an order \(\beta>1\) and a random subspace \(W\le G\) such that, with \(\alpha=1/\beta\),
\begin{equation}
\log\|f*P^\alpha\|_\beta
\le
\mathbb E\bigl[\log\|\Pi_Wf\|_\beta\bigr]\label{IV.1}
\end{equation} 
for every nonzero nonnegative function \(f\) on \(G\), and
\begin{equation}
H(\mu*P)
\le
\mathbb E\bigl[H(\mu*u_{W^\perp})\bigr]
\label{IV.2}
\end{equation}
for every probability distribution \(\mu\) on \(G\). Then, for every \(n\ge1\) and every linear subspace \(S\le G^n\),
\begin{equation}
K_P(S)
\le
\mathbb E\bigl[\dim(S\cap W^{(n)})\bigr]
\le D_P(S).
\label{IV.3}
\end{equation}
Consequently,
\begin{equation}
C_{\mathrm{CSS}}(P)
=C_{\mathrm{stab}}(P)
=1-H(P).\label{IV.4}
\end{equation}
Moreover, if \(H(P)<1\), then \(K_P(S)<D_P(S)\) for every nonzero \(S\le G^n\). 
\end{theorem}
\begin{proof}
We first establish  \eqref{IV.3}  by tensorizing the two single-letter comparisons \eqref{IV.1} and \eqref{IV.2}, and then prove the strict inequality for nonzero subspaces. Let \(\mathcal Y\) be an arbitrary finite set and \(F:G\times\mathcal Y\to[0,\infty)\) be a nonzero function. Put \(F_y=F(\cdot,y)\) and \(w_U=\Pr(W=U)\). Applying \eqref{IV.1} to each nonzero section \(F_y\) and using Hölder's inequality, we obtain
\begin{equation}
\sum_{y\in\mathcal Y}\|F_y*P^\alpha\|_\beta^\beta
\le
\sum_{y\in\mathcal Y}
\prod_{U\in\mathcal U}
\|\Pi_UF_y\|_\beta^{\beta w_U} 
\le
\prod_{U\in\mathcal U}
\left(
\sum_{y\in\mathcal Y}
\|\Pi_UF_y\|_\beta^\beta
\right)^{w_U},\label{eq1} 
\end{equation}
where factors with zero weights are omitted. Let \(T_j\) and \(\Pi_U^{(j)}\) denote convolution with \(P^\alpha\) and quotient summation over \(U\le G\) in the \(j\)th coordinate, respectively, i.e., for \(F:G^n\to[0,\infty)\), 
\[
\begin{aligned}
	&(T_jF)(e_1,\ldots,e_n)\coloneqq
	\sum_{v\in G}P(v)^\alpha
	F(e_1,\ldots,e_j-v,\ldots,e_n), \\
	&(\Pi_U^{(j)}F)(e_1,\ldots,e_j+U,\ldots,e_n)\coloneqq
	\sum_{v\in U}
	F(e_1,\ldots,e_j+v,\ldots,e_n).
\end{aligned}
\]
Then, \(\|T_jF\|_\beta^\beta=\sum_{y\in\mathcal Y}\|F_y*P^\alpha\|_\beta^\beta\) and \(\|\Pi_U^{(j)}F\|_\beta^\beta=\sum_{y\in\mathcal Y}\|\Pi_U F_y\|_\beta^\beta\), where \(\mathcal Y\) is the product of the remaining coordinate spaces. Hence, by \eqref{eq1},
\begin{equation}
	\log\|T_jF\|_\beta \le
	\sum_{U\in\mathcal U}
	w_U\log\|\Pi_U^{(j)}F\|_\beta =
	\mathbb E\big[
	\log\|\Pi_{W}^{(j)}F\|_\beta
	\big].\label{eq2}
\end{equation} 
Since \(\mathcal Y\) is arbitrary, \eqref{eq2} remains valid when some of the remaining coordinate spaces are replaced by quotient spaces.\,Moreover, operators acting on distinct coordinates commute.  Let \(W_1,\ldots,W_n\) be independent copies of \(W\). Successively applying   \eqref{eq2} in each coordinate, we obtain
\[
\begin{aligned}
	&\log\|T_1\cdots T_nF\|_\beta\\
	&\le
	\mathbb E_{W_1}\big[
	\log\|T_2\cdots T_n\Pi_{W_1}^{(1)}F\|_\beta
	\big]\\
	&\le
	\mathbb E_{W_1,W_2}\big[
	\log\|T_3\cdots T_n
	\Pi_{W_1}^{(1)}\Pi_{W_2}^{(2)}F\|_\beta
	\big]\\
	&\le\cdots\\
	&\le
	\mathbb E_{W_1,\ldots,W_n}\big[
	\log\|\Pi_{W_1}^{(1)}\cdots
	\Pi_{W_n}^{(n)}F\|_\beta
	\big].
\end{aligned}
\]
Since \(T_1\cdots T_nF =F*(P^\alpha)^{\otimes n}\) and \(\Pi_{W_1}^{(1)}\cdots\Pi_{W_n}^{(n)}F
=\Pi_{W^{(n)}}F\), we obtain, for every nonzero   function \(F:G^n\to  [0,\infty)\),
\begin{equation}
	\log\|F*(P^\alpha)^{\otimes n}\|_\beta
	\le
	\mathbb E\big[
	\log\|\Pi_{W^{(n)}}F\|_\beta
	\big].\label{IV.5}
\end{equation}
We   show that \(K_P(S)
\le
\mathbb E [\dim(S\cap W^{(n)}) ]\) for every \(S\le G^n\) by applying \eqref{IV.5} with \(F=\mathbf{1}_S\). On the one hand, \(\mathbf1_S*(P^\alpha)^{\otimes n}\) is constant on each coset \(c\in G^n/S\), with value \(a_c\coloneqq\sum_{e\in c}P^{\otimes n}(e)^\alpha\), and thus
\begin{equation}
\|\mathbf1_S*(P^\alpha)^{\otimes n}\|_\beta^\beta
=
|S|\sum_{c\in G^n/S}a_c^\beta.\notag
\end{equation}
On the other hand, the function \(\Pi_{W^{(n)}}\mathbf1_S\) takes the value \(|S\cap W^{(n)}|\) on   \(|S|/|S\cap W^{(n)}|\) cosets and vanishes elsewhere, so
\[
\|\Pi_{W^{(n)}}\mathbf1_S\|_\beta^\beta
=
|S||S\cap W^{(n)}|^{\beta-1}=|S| 2^{(\beta-1)\dim(S\cap W^{(n)})}.
\] 
Substituting the two identities into \eqref{IV.5}, we obtain
\begin{equation}
	\sum_{c\in G^n/S}a_c^\beta
	\le
	2^{(\beta-1)\mathbb E[\dim(S\cap W ^{(n)})]}.\label{eq3}
\end{equation}
Let \(E\sim P^{\otimes n}\) and \(C=E+S\). For each coset \(c\in G^n/S\) with \(q_c\coloneqq\Pr(C=c)>0\), denote by \(P_c\) the conditional distribution of \(E\) given \(C=c\). Since \(\alpha\beta=1\), we have
\[ 
a_c^\beta
=
\left(\sum_{e\in c}[q_cP_c(e)]^\alpha\right)^\beta =
q_c\,2^{(\beta-1)H_\alpha(P_c)}. 
\]
By the monotonicity of Rényi entropy and Jensen's inequality,
\begin{equation}
\begin{aligned}
\sum_{c\in G^n/S}a_c^\beta&=
\sum_{c:q_c>0}q_c\,2^{(\beta-1)H_\alpha(P_c)} \\
&\ge
\sum_{c:q_c>0}q_c\,2^{(\beta-1)H(P_c)} \\
&\ge
2^{(\beta-1)\sum_{c:q_c>0}q_cH(P_c)} \\
&=
2^{(\beta-1)K_P(S)}.
\end{aligned} \label{Renyi_Jensen}
\end{equation}
Combining \eqref{Renyi_Jensen} with \eqref{eq3} establishes \(K_P(S)\le
\mathbb E[\dim(S\cap W^{(n)})]\). Now, let \((A,B)\) be an arbitrary pair of finite-valued random variables with \(A\in G\). Take \(N\sim P\) and \((W,Z)\), where \(Z\mid W\sim u_{W^\perp}\), independently of each other and of \((A,B)\). Applying \eqref{IV.2} to the conditional distribution of \(A\) given \(B\), we obtain
\begin{equation}
\begin{aligned}
H(A+N,B) &=H(B)+H(A+N\mid B)\\
& \le H(B)+H(A+Z\mid B,W)\\
& =H(A+Z,B\mid W).
\end{aligned}\label{eq4}
\end{equation}
Let \(\mu\) be an arbitrary probability distribution on \(G^n\), and let \(W_1,\ldots,W_n\) be independent copies of \(W\). For \(0\le j\le n\), define the random probability distribution\[
Q_j
=
\left(\bigotimes_{i=1}^{j}u_{W_i^\perp}\right)
\otimes P^{\otimes(n-j)},
\] 
with \(Q_0=P^{\otimes n}\). For a fixed realization of \(W_1,\ldots,W_{j-1}\), let \(X\sim\mu\). Apply \eqref{eq4} with \(A=X_j\) and \(B=(X_i+N_i)_{i\ne j}\), where the noises \(N_i\) are mutually independent and independent of \(X\), with \(N_i\sim u_{W_i^\perp}\) for \(i<j\) and \(N_i\sim P\) for \(i>j\). The noises used in the \(j\)th coordinate are independent of \((A,B)\). This gives
\[ 
H(\mu*Q_{j-1}) =H(A+N,B) \le H(A+Z,B\mid W_j) =\mathbb E_{W_j}[H(\mu*Q_j)]. 
\]
Averaging over \(W_1,\ldots,W_{j-1}\) yields \(\mathbb E[H(\mu*Q_{j-1})]
\le
\mathbb E[H(\mu*Q_j)]\).
Iterating this inequality over \(j=1,\ldots,n\) and noting that \(Q_n=\bigotimes_{i=1}^n u_{W_i^\perp}
=
u_{(W^{(n)})^\perp}\), we obtain the tensorized Shannon comparison
\begin{equation}
	H(\mu*P^{\otimes n}) \le\mathbb E[H(\mu*Q_n)] =\mathbb E\left[
	H\left(\mu*u_{(W ^{(n)})^\perp}\right)
	\right],\notag
\end{equation}
Since \(P^{\otimes n}*u_{S^\perp}\) is uniform within each coset of \(S^\perp\), we have
\[
\begin{aligned}
	H(P^{\otimes n}*u_{S^\perp})
	&=\dim S^\perp+H(E+S^\perp)\\
	&=2n-D_P(S).
\end{aligned}
\]
Taking \(\mu=u_{S^\perp}\) in the tensorized Shannon comparison and using \(u_U*u_V=u_{U+V}\), we obtain
\[
\begin{aligned}
	2n-D_P(S)
	&\le
	\mathbb E\left[
	H\left(u_{S^\perp+(W^{(n)})^\perp}\right)
	\right]\\
	&=\mathbb E\left[
	\dim\left(S^\perp+(W^{(n)})^\perp\right)
	\right]\\
	&=2n-\mathbb E[\dim(S\cap W^{(n)})],
\end{aligned}
\] 
where the last equality follows from   \(S^\perp+(W ^{(n)})^\perp  
=
(S\cap W  ^{(n)})^\perp\).  Thus,  \(D_P(S)\ge
\mathbb E[\dim(S\cap W ^{(n)})]\). This establishes \eqref{IV.3}, and \eqref{IV.4} follows immediately from Corollary III.3. Finally, suppose that \(H(P)<1\) and \(K_P(S)=D_P(S)\) for some nonzero \(S\le G^n\). Then equality must hold in both the Rényi entropy and Jensen inequalities used to derive \eqref{Renyi_Jensen}. Equality in the former requires each positive-probability conditional law \(P_c\) to be uniform on its support, while equality in the latter requires their entropies to coincide. Hence, all such conditional laws \(P_c\) have supports of the same cardinality. Since
  \[
   -\log\max_{e\in G}P(e)\le H(P)<1,
  \] 
  there exists a unique \(e_0\in G\) with \(P(e_0)>1/2\). Thus, \(e_0^n\) is the unique largest atom of \(P^{\otimes n}\). The conditional law on the coset \(e_0^n+S\) can thus be uniform on its support only if that support is a singleton. It follows that all positive-probability conditional laws are point masses, and thus \(K_P(S)=0\). On the other hand, fix \(s=(s_1,\ldots,s_n)\in S\setminus\{0\}\). By independence,
  \[ 
  	\mathbb E[(-1)^{[s,E]}] =\prod_{i=1}^n
  	\left(\sum_{e\in G}P(e)(-1)^{[s_i,e]}\right) \ne0, 
  \] 
  since the absolute value of each factor is at least \(2P(e_0)-1>0\). If \(E+S^\perp\) were uniformly distributed on \(G^n/S^\perp\), then the above   expectation would vanish, since \(s\ne0\) induces a nontrivial character on \(G^n/S^\perp\). Hence,
  \[
  D_P(S)=\dim S-H(E+S^\perp)>0,
  \] 
  contradicting \(K_P(S)=D_P(S)=0\). This proves the strict inequality. 
\end{proof}

By Proposition III.1, under the conditions of Theorem IV.1 with \(H(P)<1\), every nonzero stabilizer space \(S\le G^n\) incurs a strictly positive coherent-information rate loss relative to the hashing bound:
\[ 
	1-H(P)-\frac1n I_c(\pi_S,\mathcal N_P^{\otimes n})
 =\frac{D_P(S)-K_P(S)}{n} 
	 >0. 
\] 
Thus, \(S=\{0\}\) uniquely maximizes the coherent information within either code class at every blocklength \(n\ge1\). 

We refer to \eqref{IV.1} and \eqref{IV.2} as the \textit{norm comparison} and the \textit{Shannon comparison}, respectively. For a random subspace \(W\le G\), define \(m_v(W) \coloneqq\Pr(v\in W)\) for \(v\in G\setminus\{0\}\) and  \(d(W) \coloneqq\mathbb E[\dim W]\). For \(0<\alpha<1\) and \(v\in G\setminus\{0\}\), define
\[
z_\alpha(P,v)
\coloneqq
\sum_{e\in G}P(e)^\alpha P(e+v)^{1-\alpha}.
\] 
The following lemma establishes necessary conditions for the two single-letter comparisons and an exact characterization of the norm comparison at order \(\beta=2\). 
\begin{lemma}
	Let \(\beta>1\) and \(\alpha=1/\beta\). If the norm comparison \eqref{IV.1} holds, then
	\begin{equation}
	\frac{\beta}{\beta-1}
	\log\|\Pi_UP^\alpha\|_\beta
	\le
	\mathbb E[\dim(U\cap W)]\label{IV.8}
	\end{equation} 
	for every \(U\le G\), and
\begin{equation}
	z_\alpha(P,v)\le m_v(W)
\label{IV.9}
\end{equation}
	for every \(v\in G\setminus\{0\}\). If the Shannon comparison \eqref{IV.2} holds, then
	\begin{equation}
		\mathbb E[\dim(U\cap W)]
		\le
		\dim U-H(\Pi_{U^\perp}P)\label{IV.10}
	\end{equation} 
	for every \(U\le G\). Consequently, if both comparisons hold, then
\begin{equation}
H_\alpha(P)\le d(W)\le2-H(P)
\label{IV.11a}
\end{equation}
	and, for every \(v\in G\setminus\{0\}\),
	\begin{equation}
\max\left\{
\frac{\beta}{\beta-1}
\log\|\Pi_{U_v}P^\alpha\|_\beta,\,
z_\alpha(P,v)
\right\} \le m_v(W)\le1-H(\Pi_{U_v}P). 
\label{IV.11b}
	\end{equation} 
	Moreover, the norm comparison \eqref{IV.1} at \(\beta=2\) holds if and only if
\begin{equation}
H_{1/2}(P) \le d(W),\qquad
\log(1+z_{1/2}(P,v)) \le m_v(W),\quad v\in G\setminus\{0\}. 
\label{IV.12}
\end{equation} 
	In particular, if \eqref{IV.1} holds for some \(\beta>2\), then it also holds at \(\beta=2\) with the same distribution of \(W\). 
\end{lemma}
\begin{proof}
See Appendix II-A. 
\end{proof}

Since the Shannon comparison is independent of \(\beta\), Lemma IV.2 shows that it suffices to consider \(\beta\in(1,2]\) when applying Theorem IV.1. The necessary conditions in Lemma IV.2 will be adopted in Sections V and VI to identify suitable channel parameters and comparison orders. Next, we establish a monotonicity property that allows hashing optimality to be extended from a given Pauli distribution to its convolution predecessors.

\begin{proposition}
Let \(P,Q\) be probability distributions on \(G\) such that \(Q=P*\nu\) for some probability distribution \(\nu\) on \(G\). Then, for every \(n\ge1\) and every linear subspace \(S\le G^n\),
\begin{equation}
K_P(S)\le K_Q(S),
\qquad
D_P(S)\ge D_Q(S).
\label{IV.15}
\end{equation}
In particular, for either \(\mathcal K\in\{\mathrm{CSS},\mathrm{stab}\}\), \(C_{\mathcal K}(Q)=1-H(Q)\) implies \(C_{\mathcal K}(P)=1-H(P)\).
\end{proposition}
\begin{proof}
See Appendix II-B.
\end{proof}
In the following sections, we use the above results to establish exact capacities for specific classes of Pauli channels.

\section{Independent Bit and Phase Errors} 
Consider the Pauli channel with independent bit and phase errors, whose error distribution is given by
\[
P_{a,b}
=
\big((1-a)(1-b),\,a(1-b),\,ab,\,(1-a)b\big),
\] 
where \(a,b\in[0,1/2]\) are the bit- and phase-error probabilities, respectively.   Under the binary representation \(G=\mathbb F_2^2\), we have \(P_{a,b}=B_a\otimes B_b\), and hence \(H(P_{a,b})=h(a)+h(b)\). For \(t\in[0,1/2]\) and \(0<\alpha<1\), define
\begin{equation}
z_\alpha(t)\coloneqq
(1-t)^\alpha t^{1-\alpha}
+t^\alpha(1-t)^{1-\alpha}.\label{V.1}
\end{equation}
 For \(1<\beta\le2\), set
\[
M_\beta(t)\coloneqq
\max\{H_{1/\beta}(B_t),z_{1/\beta}(t)\}.
\]
By the product structure of \(P_{a,b}\),  it follows that   \(z_\alpha(P_{a,b},(1,0))=z_\alpha(a)\) and \(z_\alpha(P_{a,b},(0,1))=z_\alpha(b)\). The following theorem identifies a region in which the hashing bound gives the exact capacities of both CSS and stabilizer codes.
\begin{theorem}
Suppose that, for some \(\beta\in[3/2,2]\),
\begin{equation}
M_\beta(a)+h(b) \le1,\qquad
M_\beta(b)+h(a) \le1.\label{V.2}
\end{equation}
Then
\begin{equation}
C_{\mathrm{CSS}}(P_{a,b})
=
C_{\mathrm{stab}}(P_{a,b})
=
1-h(a)-h(b).\label{V.3}
\end{equation}
Moreover, the conditions of Theorem IV.1 for \(P_{a,b}\) are feasible if and only if \eqref{V.2} holds for some \(\beta\in[3/2,2]\).
\end{theorem}

For the symmetric case \(a=b=t\), define
\[
M(t)\coloneqq\min_{\beta\in[3/2,2]}M_\beta(t).
\] 
Then \eqref{V.2} reduces to \(M(t)+h(t)\le1\). As shown in the proof of Theorem V.1, \(M(t)+h(t)\) is continuous and strictly increasing from \(0\) to \(2\) on \([0,1/2]\). Let \(t_\star\)  be the unique solution of \(M(t)+h(t)=1\).  
Numerically, \(t_\star\approx0.08539416\). Thus, by Theorem V.1, the hashing bound gives the exact capacities of CSS and stabilizer codes in the low-noise regime:
\[ 
	C_{\mathrm{CSS}}(P_{t,t})
	=
	C_{\mathrm{stab}}(P_{t,t})
	=
	1-2h(t),
	\qquad 0\le t\le t_\star. 
\] 
At the endpoint \(t=t_\star\), the common capacity is approximately \(0.15818736\) qubits per channel use.

The proof of Theorem V.1 relies on two sharp binary comparisons and their extensions to the product distribution \(P_{a,b}\).
\begin{lemma}
For every probability distribution \(\mu\) on \(\mathbb F_2\) and every \(t\in[0,1/2]\),
\begin{equation}
H(\mu*B_t)
\le
(1-h(t))H(\mu)+h(t).\label{V.5}
\end{equation}
\end{lemma}
\begin{proof}
See Appendix III-A.
\end{proof}
To extend the binary inequality \eqref{V.5} to distributions on \(G\), for each \(v\in G\setminus\{0\}\), consider the error distribution
\[
B_t^{(v)}\coloneqq(1-t)\delta_0+t\delta_v.
\] 
Since \(B_t^{(v)}\) is supported on  \(U_v=\{0,v\}\), convolution with \(B_t^{(v)}\) acts as a binary convolution within each coset of \(U_v\). For an arbitrary probability distribution \(\mu\) on \(G\), let \(A\sim\mu\) and \(N\sim B_t^{(v)}\) be independent, and put \(J=A+U_v\). Since \(N\in U_v\), we have \(A+N+U_v=J\). Applying \eqref{V.5} to the conditional distribution of \(A\) given \(J\), we obtain \(H(A+N\mid J)
\le(1-h(t))H(A\mid J)+h(t)\). Thus,
\begin{equation}
\begin{aligned}
	H(\mu*B_t^{(v)})
	&=H(J)+H(A+N\mid J)\\
	&\le H(J)+(1-h(t))H(A\mid J)+h(t)\\
	&=(1-h(t))H(A)+h(t)[H(J)+1]\\
	&=(1-h(t))H(\mu)
	+h(t)H(\mu*u_{U_v}),
\end{aligned}
\label{V.6}
\end{equation} 
where the last equality follows since \(\mu*u_{U_v}\) is uniform within each coset of \(U_v\), with the coset distribution given by \(J\). Since \(G^\perp=\{0\}\) and \(U_v^\perp=U_v\), \eqref{V.6} is precisely the Shannon comparison \eqref{IV.2} for \(B_t^{(v)}\), with a random subspace \(W\le G\) distributed according to
\begin{equation}
\Pr(W=G)=1-h(t),
\qquad
\Pr(W=U_v)=h(t).
\label{V.7}
\end{equation}

We next establish the corresponding sharp binary norm comparison.
\begin{lemma}
	Let \(t\in[0,1/2]\), \(1<\beta\le2\), \(\alpha=1/\beta\), and \(u\in[0,1]\). Then
	\begin{equation}
		\|f*B_t^\alpha\|_\beta
		\le
		\|f\|_\beta^{1-u}\|f\|_1^u\label{V.8}
	\end{equation}
	holds for every nonzero nonnegative function \(f\) on \(\mathbb F_2\) if and only if \(u\ge M_\beta(t)\).
\end{lemma}
\begin{proof}
See Appendix III-B.
\end{proof}
\begin{proof}[Proof of Theorem V.1]
Let \(v_X=(1,0)\) and \(v_Z=(0,1)\). For convenience, write \(U_X=U_{v_X}\) and \(U_Z=U_{v_Z}\). Then
\[
P_{a,b}
=B_a\otimes B_b
=B_a^{(v_X)}*B_b^{(v_Z)}.
\] 
Suppose that \eqref{V.2} holds for some \(\beta\in[3/2,2]\), with \(\alpha=1/\beta\), and set
\[
r_a\coloneqq 1-h(a),\qquad r_b\coloneqq 1-h(b).
\] 
We first establish the Shannon comparison for \(P_{a,b}\). By \eqref{V.6} and \eqref{V.7}, the distributions \(B_a^{(v_X)}\) and \(B_b^{(v_Z)}\) satisfy the Shannon comparison  \eqref{IV.2} with random subspaces \(W_a\) and \(W_b\), respectively, where
\[
\begin{aligned}
	\Pr(W_a=G)&=r_a,\qquad
	\Pr(W_a=U_X)=1-r_a,\\
	\Pr(W_b=G)&=r_b,\qquad\,\,
	\Pr(W_b=U_Z)=1-r_b.
\end{aligned}
\] 
Let \(W_a\) and \(W_b\)   be independent and put \(W=W_a\cap W_b\). Successively applying the Shannon comparisons for \(B_b^{(v_Z)}\) and \(B_a^{(v_X)}\), we obtain, for every probability distribution \(\mu\) on \(G\),
\begin{equation}
\begin{aligned}
	H(\mu*P_{a,b})&=H(\mu*B_a^{(v_X)}*B_b^{(v_Z)})\\
	& \le
	\mathbb E_{W_b}\left[
	H(\mu*B_a^{(v_X)}*u_{W_b^\perp})
	\right]\\
	& \le
	\mathbb E_{W_a,W_b}\left[
	H(\mu*u_{W_a^\perp}*u_{W_b^\perp})
	\right]\\
	& =
	\mathbb E\left[H(\mu*u_{W^\perp})\right],
\end{aligned}\label{V.16}
\end{equation}  
where the second inequality follows by applying the Shannon comparison for \(B_a^{(v_X)}\) to \(\mu*u_{W_b^\perp}\) for each realization of \(W_b\),\,and the last equality follows from \(u_{W_a^\perp}*u_{W_b^\perp}
=u_{W_a^\perp+W_b^\perp}
=u_{(W_a\cap W_b)^\perp}\).
Thus, \(W\) satisfies the Shannon comparison \eqref{IV.2} for \(P_{a,b}\). 
By the construction of \(W_a\) and \(W_b\), we have \(v_X\in W\) if and only if \(W_b=G\), and \(v_Z\in W\) if and only if \(W_a=G\).\,Thus, \(W\) is equivalently generated by independently including \(v_X\) and \(v_Z\) with probabilities \(r_b\) and \(r_a\), respectively, i.e.,
\begin{equation}
\begin{aligned}
	\Pr(W=\{0\})&=(1-r_b)(1-r_a),\\
	\Pr(W=U_X)&=r_b(1-r_a),\\
	\Pr(W=U_Z)&=(1-r_b)r_a,\\
	\Pr(W=G)&=r_br_a.
\end{aligned}
\label{V.17}
\end{equation}
 We next establish the norm comparison for \(P_{a,b}\) with the same random subspace \(W\). By \eqref{V.2}, we have
\begin{equation}
r_b\ge M_\beta(a),
\qquad
r_a\ge M_\beta(b).
\label{V.18}
\end{equation}
 Let \(T_X\) and \(T_Z\) denote convolution with \(B_a^\alpha\) and \(B_b^\alpha\) in the first and second coordinates of \(G\), respectively. Since \(P_{a,b}=B_a\otimes B_b\), we have \(T_XT_Zf=f*P_{a,b}^\alpha\). For a nonzero nonnegative function \(F\) on \(G\), write \(F_z(x)=F(x,z)\). By Lemma V.3, \eqref{V.18}, and Hölder's inequality,
 \[
 \begin{aligned}
 	\|T_XF\|_\beta^\beta
 	&=\sum_{z\in\mathbb F_2}
 	\|F_z*B_a^\alpha\|_\beta^\beta\\
 	&\le
 	\sum_{z\in\mathbb F_2}
 	\|F_z\|_\beta^{\beta(1-r_b)}
 	\|F_z\|_1^{\beta r_b}\\
 	&\le
 	\left(\sum_z\|F_z\|_\beta^\beta\right)^{1-r_b}
 	\left(\sum_z\|F_z\|_1^\beta\right)^{r_b}\\
 	&=\|F\|_\beta^{\beta(1-r_b)}
 	\|\Pi_{U_X}F\|_\beta^{\beta r_b},
 \end{aligned}
 \]
Here, factors with zero exponents are omitted, and zero sections contribute zero. Similarly, applying the same argument to the second coordinate, we obtain
\begin{equation}
 \begin{aligned}
	\|T_XF\|_\beta
	&\le\|F\|_\beta^{1-r_b}
	\|\Pi_{U_X}F\|_\beta^{r_b},\\
	\|T_ZF\|_\beta
	&\le\|F\|_\beta^{1-r_a}
	\|\Pi_{U_Z}F\|_\beta^{r_a}.
\end{aligned}
\label{V.19}
\end{equation}
Moreover, identifying \(G/U_X\) with the second coordinate of \(G\), we have
\[
\Pi_{U_X}(T_Zf)
=(\Pi_{U_X}f)*B_b^\alpha,
\qquad
\|\Pi_{U_X}f\|_1=\|f\|_1.
\]
Successively applying \eqref{V.19} and Lemma V.3, we obtain
\[
\begin{aligned}
	&\|f*P_{a,b}^\alpha\|_\beta
	=\|T_XT_Zf\|_\beta\\
	&\le
	\|T_Zf\|_\beta^{1-r_b}
	\|\Pi_{U_X}(T_Zf)\|_\beta^{r_b}\\
	&\le
	\left(
	\|f\|_\beta^{1-r_a}
	\|\Pi_{U_Z}f\|_\beta^{r_a}
	\right)^{1-r_b}\\
	&\quad \cdot
	\left(
	\|\Pi_{U_X}f\|_\beta^{1-r_a}
	\|f\|_1^{r_a}
	\right)^{r_b}\\
	&=
	\prod_{U\in\mathcal U}
	\|\Pi_Uf\|_\beta^{\Pr(W=U)},
\end{aligned}
\] 
where the last equality follows from \eqref{V.17} and the identities \(\|\Pi_{\{0\}}f\|_\beta=\|f\|_\beta\) and \(\|\Pi_Gf\|_\beta=\|f\|_1\). Taking logarithms yields the norm comparison \eqref{IV.1}.  Thus,    \(W\) satisfies both single-letter comparisons \eqref{IV.1} and \eqref{IV.2}, and \eqref{V.3} follows from Theorem\,\,IV.1.

We now establish the necessity of \eqref{V.2} within the framework of Theorem IV.1. Suppose that both single-letter comparisons \eqref{IV.1} and \eqref{IV.2} hold for \(P_{a,b}\) with some order \(\beta>1\) and a random subspace \(W\le G\). By Lemma IV.2, we may assume that \(1<\beta\le2\). Set \(\alpha=1/\beta\). Since \(P_{a,b}=B_a\otimes B_b\), we have \( \Pi_{U_X}P_{a,b}^\alpha
=\big[(1-a)^\alpha+a^\alpha\big]B_b^\alpha\), so by \(\|B_b^\alpha\|_\beta=1\), 
 \[
 \frac{\beta}{\beta-1}
 \log\|\Pi_{U_X}P_{a,b}^\alpha\|_\beta
 =H_\alpha(B_a).
 \] 
 Moreover, \(z_\alpha(P_{a,b},v_X)=z_\alpha(a)\) and \(H(\Pi_{U_X}P_{a,b})=h(b)\). Applying \eqref{IV.11b} to \(v_X\) and similarly to \(v_Z\), we obtain
 \[
 \begin{aligned}
 	M_\beta(a)&\le m_{v_X}(W)\le1-h(b),\\
 	M_\beta(b)&\le m_{v_Z}(W)\le1-h(a).
 \end{aligned}
 \] 
 It remains to show that restricting \(\beta\) to \([3/2,2]\) entails no loss of generality. To this end, we first establish
\begin{equation}
 H_{2/3}(B_t)\le z_{2/3}(t),
\qquad t\in[0,1/2].
\label{V.24}
\end{equation}
Let \(x=t^{1/3}\), \(y=(1-t)^{1/3}\), and \(z=z_{2/3}(t)=xy(x+y)\in[0,1]\). Since \((x+y)^3=1+3z\) and \((x^2+y^2)(x+y)=1+z\),  
 \[
 \begin{aligned}
 	H_{2/3}(B_t) =3\log(x^2+y^2) =\log\frac{(1+z)^3}{1+3z}.
 \end{aligned}
 \] 
 Thus, it suffices to show that
 \[
 \psi(z)\coloneqq
 z\ln2-3\ln(1+z)+\ln(1+3z)\ge0
 \] 
 for \(z\in[0,1]\). Note that \(\psi(0)=\psi(1)=0\) and  
 \[
 \psi'(z)
 =
 \frac{
 	3(\ln2)z^2+(4\ln2-6)z+\ln2
 }
 {(1+z)(1+3z)}.
 \] 
 The numerator is a quadratic polynomial with a positive leading coefficient, positive at \(z=0\) and negative at \(z=1\). Thus, \(\psi'\) has exactly one zero in \((0,1)\), at which its sign changes from positive to negative. It follows that \(\psi (z)\ge0\) on \([0,1]\), which establishes \eqref{V.24}. Moreover, for \(0<t<1/2\), 
\begin{equation}
z_\alpha(t)
=
2\sqrt{t(1-t)}
\cosh\left[
\left(\alpha-\frac12\right)
\ln\frac{1-t}{t}
\right],
\label{V.25}
\end{equation} 
Thus, \(z_\alpha(t)\) is strictly increasing in \(\alpha\in[1/2,1)\) for \(0<t<1/2\), and is nondecreasing in \(\alpha\in[1/2,1)\)  for every \(t\in[0,1/2]\).  Hence, for every \(\beta\in(1,3/2)\) and every \(t\in[0,1/2]\),    by \eqref{V.24},
 \[ 
 	M_\beta(t) \ge z_{1/\beta}(t) \ge z_{2/3}(t) =M_{3/2}(t). 
 \]
Therefore, any order \(\beta\in(1,3/2)\) satisfying the necessary conditions can be replaced by \(\beta=3/2\), so restricting \(\beta\) to \([3/2,2]\) entails no loss of generality. This establishes the necessity of \eqref{V.2}.
  
 Finally, we establish the claims concerning the symmetric case \(a=b=t\). For each fixed \(\beta\in[3/2,2]\), both \(H_{1/\beta}(B_t)\) and \(z_{1/\beta}(t)\) are nondecreasing in \(t\in[0,1/2]\). Indeed, both functions are concave in \(t\) and symmetric about \(t=1/2\), by\,the\,concavity of \(x^\alpha\), \(\log x\), and \(x^\alpha y^{1-\alpha}\) for \(0<\alpha<1\). Hence, \(M(t)=\min_{\beta\in[3/2,2]}M_\beta(t)\)
 is nondecreasing in \(t\). Moreover,  \(M_\beta(t)\) is jointly continuous in \((\beta,t)\) and  \([3/2,2]\) is compact, so \(M(t)\) is continuous. Since \(h(t)\) is strictly increasing on \([0,1/2]\), \(M(t)+h(t)\) is continuous and strictly increasing, with \(M(0)+h(0)=0\) and \(M(1/2)+h(1/2)=2\). Thus, there exists a unique \(t_\star\in(0,1/2)\) such that \(M(t_\star)+h(t_\star)=1\). This completes the proof. 
\end{proof}
We conclude this section by identifying a zero-capacity region for \(P_{a,b}\). By the product structure of \(P_{a,b}\), we have
\[
\begin{aligned}
	\sum_{e\in G}P_{a,b}(e)^2
	-4\sqrt{\prod_{e\in G}P_{a,b}(e)}&=\big[(1-a)^2+a^2\big]\big[(1-b)^2+b^2\big] -4a(1-a)b(1-b)\\
	& =\frac12\big[(1-2a)^2+(1-2b)^2\big].
\end{aligned}
\] 
Thus, by Theorem III.4, the channel \(\mathcal N_{P_{a,b}}\) is antidegradable if and only if
\[
(1-2a)^2+(1-2b)^2\le1,
\] 
in which case \(C_{\mathrm{CSS}}(P_{a,b})
=C_{\mathrm{stab}}(P_{a,b})
=Q(\mathcal N_{P_{a,b}})=0\). For the symmetric case \(a=b=t\), all three capacities vanish for \(\frac12 (1- 1 /\sqrt2  )
\le t\le\frac12\),
where the lower endpoint is approximately \(0.14644661\).

\section{The Depolarizing Channel}
Consider the depolarizing channel with error distribution
\[
P_p=\left(1-p,\frac p3,\frac p3,\frac p3\right),
\] 
where \(p\in[0,1]\) denotes the total probability of a nonidentity Pauli error. For convenience, define
\[
\begin{aligned}
	H_p&\coloneqq H(P_p)=h(p)+p\log3,\\
	h_p&\coloneqq H(\Pi_{U_v}P_p)=h(2p/3),
\end{aligned}
\] 
where the latter is independent of \(v\in G\setminus\{0\}\). Similarly, for \(0<\alpha<1\), the affinity \(z_\alpha(P_p,v)\) is independent of \(v\in G\setminus\{0\}\) and is given by
\begin{equation}
	Z_\alpha(p) \coloneqq z_\alpha(P_p,v) =\frac{2p}{3}
+(1-p)^\alpha\left(\frac p3\right)^{1-\alpha} +(1-p)^{1-\alpha}\left(\frac p3\right)^\alpha. 
\label{VI.1}
\end{equation} 
We establish the exact capacities of CSS and stabilizer codes over the depolarizing channel in the low-noise regime.
\begin{theorem}
	There exists a unique pair \((p_\star,\beta_\star)
	\in(0,3/4)\times(1,2)\) satisfying
	\begin{equation}
		H_{1/\beta_\star}(P_{p_\star})+H_{p_\star} =2,\qquad
		Z_{1/\beta_\star}(p_\star)+h_{p_\star}=1.\label{VI.2}
	\end{equation}
	For every \(p\in[0,p_\star]\),
	\begin{equation}
		C_{\mathrm{CSS}}(P_p)
		=
		C_{\mathrm{stab}}(P_p)
		=
		1-h(p)-p\log3.\label{VI.3}
	\end{equation}  
\end{theorem}

Numerically, \(p_\star\approx0.14639457\) and \(\beta_\star\approx1.56411013\). \footnote{The certified region \([0,p_\star]\) includes many error probabilities considered in numerical studies of quantum LDPC codes under the code-capacity depolarizing noise model (see, e.g.,\cite{PanteleevKalachev2021}), thus providing an exact asymptotic rate benchmark for these codes.} At \(p=p_\star\), the common capacity is approximately \(0.16722640\)\,qubits per channel use. As shown in the proof, \(p_\star\) is also the largest depolarizing error probability for which the conditions of Theorem IV.1 can be satisfied. This does not, however, preclude hashing optimality beyond \(p_\star\).

The proof proceeds by establishing the two single-letter comparisons in Theorem IV.1 at \(p=p_\star\) and then applying Proposition IV.3 to extend the exact capacity equality to the entire interval \([0,p_\star]\).  For \(p\in[0,3/4]\), consider a random subspace \(W_p\le G\) distributed according to
\begin{equation}
\begin{aligned}
	\Pr(W_p=\{0\})&=w_0\coloneqq2H_p-3h_p,\\
	\Pr(W_p=U_v)&=w_1\coloneqq2h_p-H_p,
	\quad v\in G\setminus\{0\},\\
	\Pr(W_p=G)&=w_G\coloneqq1+H_p-3h_p.
\end{aligned}
\label{VI.4}
\end{equation}
These weights are chosen to attain the upper bounds in \eqref{IV.11a} and \eqref{IV.11b}, namely,
\begin{equation}
\begin{aligned}
	m_v(W_p)&=w_1+w_G=1-h_p,
	\quad v\in G\setminus\{0\},\\
	d(W_p)&=3w_1+2w_G=2-H_p.
\end{aligned} \notag
\end{equation}
At the parameter pair \((p_\star,\beta_\star)\) defined by \eqref{VI.2}, these identities yield
\[ 
	m_v(W_{p_\star}) =Z_{1/\beta_\star}(p_\star),\qquad
	d(W_{p_\star}) =H_{1/\beta_\star}(P_{p_\star}). 
\] 
Thus, the necessary conditions \eqref{IV.9} and \eqref{IV.8} with \(U=G\) for the norm comparison also hold with equality. We first establish the Shannon comparison for \(W_p\) throughout the interval \([0,3/4]\).
\begin{lemma}
For every \(p\in[0,3/4]\), the weights in \eqref{VI.4} define a probability distribution on the subspaces of \(G\). Moreover, for every probability distribution \(\mu\) on \(G\),
\begin{equation}
H(\mu*P_p)
\le
\mathbb E\big[H(\mu*u_{W_p^\perp})\big].
\label{VI.6}
\end{equation}
\end{lemma}
\begin{proof}
See Appendix IV-A.
\end{proof}
The following lemma establishes the norm comparison at the parameter pair defined by \eqref{VI.2}.
\begin{lemma}
Let \((p,\beta)=(p_\star,\beta_\star)\) and \(\alpha=1/\beta\). Then, for every nonzero nonnegative function \(f\) on \(G\),
\begin{equation}
\log\|f*P_p^\alpha\|_\beta
\le
\mathbb E\big[\log\|\Pi_{W_p}f\|_\beta\big],
\label{VI.7}
\end{equation}
where \(W_p\) is distributed according to \eqref{VI.4}.
\end{lemma}
\begin{proof}
See Appendix IV-B.
\end{proof}
\begin{proof}[Proof of Theorem VI.1]
We first establish the existence and uniqueness of the parameter pair in \eqref{VI.2}. For \((p,\beta)\in(0,3/4)\times(1,2]\), define
\[
\begin{aligned}
	F(p,\beta)
	&\coloneqq H_{1/\beta}(P_p)+H_p-2,\\
	J(p,\beta)
	&\coloneqq1-h_p-Z_{1/\beta}(p).
\end{aligned}
\] 
We   examine the monotonicity of \(F\) and \(J\) in both arguments \(p\) and \(\beta\). For \(0<p<q<3/4\), \(P_q\) is a strict convex combination of \(P_p\) and \(u_G\). By the concavity of Shannon entropy and Rényi entropy of orders in \((0,1)\), both \(H_p\) and \(H_{1/\beta}(P_p)\) are strictly increasing in \(p\). Moreover, by the strict monotonicity of Rényi entropy in its order for a nonuniform full-support distribution, \(F(p,\beta)\) is strictly increasing in \(\beta\). On the other hand, using the binary affinity \(z_\alpha\) defined in \eqref{V.1}, we can write
\[
Z_\alpha(p)
=\frac{2p}{3}
+\left(1-\frac{2p}{3}\right)
z_\alpha\left(\frac{p}{3-2p}\right). 
\] 
By the concavity and symmetry of \(z_\alpha(t)\), as shown in Section V, \(z_\alpha(t)\) is nondecreasing in \(t\in[0,1/2]\) for every \(0<\alpha<1\). Moreover, by \eqref{V.25}, it is strictly increasing in \(\alpha\in[1/2,1)\) for \(0<t<1/2\). Since
\[
1-Z_\alpha(p)
=
\left(1-\frac{2p}{3}\right)
\left[
1-z_\alpha\left(\frac{p}{3-2p}\right)
\right],
\] 
\(Z_\alpha(p)\) is nondecreasing in \(p\in[0,3/4]\). Together with the strict increase of \(p\mapsto h_p\), this shows that \(J(p,\beta)\) is strictly decreasing in \(p\) and strictly increasing in \(\beta\). Since \(F\) is strictly increasing in both \(p\) and \(\beta\), whereas \(J\) is strictly decreasing in \(p\) and\,\,strictly increasing in \(\beta\), the system \(F(p,\beta)=J(p,\beta)=0\) has at most one solution  in \((0,3/4)\times(1,2)\). The existence of a solution, together with the parameter bounds
\begin{equation}
0.146394 <p_\star<0.146395,\qquad
1.56409 <\beta_\star<1.56413, 
\label{VI.9}
\end{equation} 
is established in Appendix IV-C. This proves the existence and uniqueness of the parameter pair. At \((p,\beta)=(p_\star,\beta_\star)\), Lemmas VI.2 and VI.3 establish the Shannon and norm comparisons, respectively, with the same random subspace \(W_{p_\star}\), so by Theorem IV.1, \(C_{\mathrm{CSS}}(P_{p_\star})
=C_{\mathrm{stab}}(P_{p_\star})
=1-H_{p_\star}\). 
To extend the capacity equality to smaller error probabilities, note that
\[
P_p=\left(1-\frac{4p}{3}\right)\delta_0
+\frac{4p}{3}u_G
\] 
for \(p\in[0,3/4]\). Thus, for \(p,q\in[0,3/4]\), \(P_p*P_q=P_{p+q-4pq/3}\).
For any \(p\in[0,p_\star]\), choosing \(q=(p_\star-p)/(1-4p/3) \in[0,3/4]\)
gives \(P_p*P_q=P_{p_\star}\). Thus, by Proposition IV.3, \(C_{\mathrm{CSS}}(P_p)
=C_{\mathrm{stab}}(P_p)
=1-H_p\). This establishes \eqref{VI.3}.

Finally, we show that \(p_\star\) is also the largest depolarizing error probability for which the conditions of Theorem IV.1 can be satisfied. For \(0<p<3/4\), Lemma IV.2 shows that these conditions necessarily imply
\[
F(p,\beta)\le0,\qquad J(p,\beta)\ge0
\] 
for some \(\beta\in(1,2]\). For \(p_\star<p<3/4\), if \(\beta\ge\beta_\star\), then by the monotonicity of \(F\),
\[
F(p,\beta)
\ge F(p,\beta_\star)
>F(p_\star,\beta_\star)=0;
\] 
otherwise, by the monotonicity of \(J\),
\[
J(p,\beta)
\le J(p,\beta_\star)
<J(p_\star,\beta_\star)=0.
\] 
For \(3/4\le p\le1\), the concavity of \(p\mapsto H_p\), together with \(H_{3/4}=2\) and \(H_1=\log3\), gives \(H_p\ge\log3\). Thus, 
\[H_{1/\beta}(P_p)\ge H_p\ge\log3>1,\]
which violates the necessary condition \eqref{IV.11a}. Hence, no \(p>p_\star\) satisfies the conditions of Theorem IV.1. This completes the proof. 
\end{proof}
We conclude this section by identifying a zero-capacity region for the depolarizing channel. For \(p\in[0,3/4]\),  \(\max_{e\in G}P_p(e)=1-p\), so by Theorem III.4, the channel \(\mathcal N_{P_p}\) is antidegradable if and only if \(\sqrt{1-p}\le3\sqrt{p/3}\),
or, equivalently, \(p\ge1/4\). For \(p\in[3/4,1]\), the antidegradability condition in Theorem III.4 is always satisfied, since the three nonidentity error probabilities coincide and are maximal. Therefore, we have
\[ 
	C_{\mathrm{CSS}}(P_p)
	 =C_{\mathrm{stab}}(P_p)
	=Q(\mathcal N_{P_p})=0,\qquad 1/4\le p\le1. 
\]

\section{Conclusion and Future Directions}
 In this paper, we have established exact single-letter capacity formulas for CSS and stabilizer codes over memoryless qubit Pauli channels in explicit low-noise regions. Our approach builds on a unified entropic characterization of the two\,\,capacities, in which the difference between the error ambiguity and the syndrome entropy deficit determines the net coherent-information gain over the block hashing quantity. By bounding these two quantities from opposite sides by a common expected subspace-intersection dimension, we have developed a single-letter criterion for hashing optimality that applies uniformly over all blocklengths. Using this criterion, we have established hashing optimality for both code classes over an explicit region of independent bit and phase error probabilities and over the depolarizing channel throughout \(0\le p\le p_\star\), where \(p_\star\approx0.14639457\). The resulting capacity formulas also provide upper bounds on the asymptotically achievable rates of more structured subclasses of stabilizer codes, including qLDPC codes, under the same noise model.
 
Beyond establishing hashing optimality, the capacity characterization in Theorem III.2  provides a framework for investigating achievable rates exceeding the hashing bound. Specifically, for either code class \(\mathcal K\), the strict inequality \(C_{\mathcal K}(P)>[1-H(P)]_+\) holds if and only if there exist a finite blocklength \(n\) and a stabilizer space \(S\in\mathcal S_{\mathcal K}(n)\) such that
\[
K_P(S)-D_P(S)>n[H(P)-1]_+.
\]
 This characterization identifies the normalized entropy difference \([K_P(S)-D_P(S)]/n\) as a natural objective for the construction and computational search of finite-length codes. Such a code need not itself achieve low entanglement infidelity, since the concatenation scheme in the proof of Theorem III.2, using an outer CSS code, achieves asymptotic rates arbitrarily close to its normalized coherent information. Furthermore, if \(Q=P*\nu\) and \(H(Q)\le1\), then \(H(P)\le H(Q)\le1\), and by Proposition IV.3, any stabilizer space witnessing the suboptimality of the hashing bound at \(P\) also provides such a witness at \(Q\). Thus, while the suboptimality of the hashing bound can be established by a finite-length construction, establishing its optimality generally requires control over all blocklengths. An interesting direction for future research is to identify algebraic structures that systematically yield positive coherent-information gains and to quantify the resulting improvements in achievable rates.
 
On the converse side, Theorems V.1 and VI.1 characterize the limits of Theorem IV.1 for the two channel families considered in this paper. In particular, the hashing-optimality regions established by the criterion in Theorem IV.1 cannot be enlarged\,\,merely by varying the comparison order or the distribution of the random subspace. The criterion, however, establishes a stronger comparison than that required by Corollary III.3: it bounds the two entropy quantities separately through a common intermediate quantity and establishes their comparison for all linear subspaces, rather than only for stabilizer or CSS spaces. A natural direction for future research is therefore to develop sharper entropy comparison inequalities that exploit the isotropic structure of stabilizer spaces or the additional product structure of CSS spaces. Another promising direction is to control the difference \(K_P(S)-D_P(S)\) directly, thereby avoiding the potential loss arising from separate bounds on the two terms. Either approach may lead to larger regions of provable hashing optimality beyond those covered by the present criterion.
 
A natural open problem is whether the capacities of CSS and stabilizer codes over general Pauli channels admit single-letter characterizations, including regimes where degenerate codes outperform the hashing bound. It is also of interest to determine whether the two capacities coincide beyond the regions established in this paper. Finally, whether the hashing bound is tight for the unrestricted quantum capacity in the low-noise regime remains an open question. Extending the present results to the unrestricted setting would require converse techniques capable of controlling the coherent information of arbitrary quantum input states uniformly over all blocklengths, rather than only that of maximally mixed stabilizer-code states.

{
\appendices
\renewcommand{\thetheorem}{\thesection-\Alph{subsection}.\arabic{theorem}}
\section{Proof  of Proposition III.1}
Recall that \(T=E+S^\perp\) denotes the syndrome and \(L=(E-e_T)+S\) denotes the residual logical error label, where \(e_t\in t\) is a fixed representative of each syndrome coset \(t\in G^n/S^\perp\). For each \(\ell\in S^\perp/S\), choose a representative \(u_\ell\in\ell\) and define
\[ 
V_{t,\ell} \coloneqq\sigma_{e_t+u_\ell}V,\qquad
|\psi_{t,\ell}\rangle \coloneqq(I_R\otimes V_{t,\ell})|\Phi_k\rangle. 
\] 
Let \(Q_t\) denote the orthogonal projector onto the syndrome subspace \(\sigma_{e_t}\mathcal C_S\). Since \(u_\ell\in S^\perp\), the Pauli operator \(\sigma_{u_\ell}\) preserves \(\mathcal C_S\), and hence \(V_{t,\ell}V_{t,\ell}^\dagger=Q_t\). Moreover, the syndrome subspaces corresponding to distinct cosets of \(S^\perp\) are mutually orthogonal. Since each has dimension \(2^k\) and \(|G^n/S^\perp|=2^{n-k}\), they form an orthogonal decomposition of \(\mathcal H_n\), so that \(\sum_tQ_t=I_{\mathcal H_n}\). We next establish the orthogonality of the states \(|\psi_{t,\ell}\rangle\). By the definition of \(|\Phi_k\rangle\),
\[
\begin{aligned}
	\langle\psi_{t,\ell}|\psi_{t',\ell'}\rangle
	&=2^{-k}\operatorname{Tr}
	\left(V_{t,\ell}^\dagger V_{t',\ell'}\right)\\
	&=\operatorname{Tr}
	\left(
	\pi_S\sigma_{e_t+u_\ell}^\dagger
	\sigma_{e_{t'}+u_{\ell'}}
	\right).
\end{aligned}
\] 
Since the Pauli expansion of \(\pi_S\) is supported on \(S\),   \(\operatorname{Tr}(\pi_S\sigma_e)=0\) for every \(e\notin S\). Moreover, distinct pairs \((t,\ell)\) label distinct cosets \(e_t+u_\ell+S\). It follows that
\[
\langle\psi_{t,\ell}|\psi_{t',\ell'}\rangle
=\mathbf 1\{t=t',\,\ell=\ell'\}.
\] 
For each fixed \(t\), the \(4^k\) orthonormal states \(|\psi_{t,\ell}\rangle\) belong to the \(4^k\)-dimensional space \(\mathcal H_R\otimes(\sigma_{e_t}\mathcal C_S)\). Therefore,
\[
\sum_\ell|\psi_{t,\ell}\rangle
\langle\psi_{t,\ell}|
=I_R\otimes Q_t.
\] 
Write \(q(t,\ell)\coloneqq\Pr(T=t,L=\ell)\). Since errors in the same coset of \(S\) act identically on \(\mathcal C_S\) up to a global phase, the joint reference–output state before recovery is given by
\[
\begin{aligned}
	\omega
	&\coloneqq
	\big(\operatorname{id}_R\otimes
	(\mathcal N_P^{\otimes n}\circ\mathcal V)\big)(\Phi_k)\\
	&=\sum_{t,\ell}q(t,\ell)
	|\psi_{t,\ell}\rangle\langle\psi_{t,\ell}|\\
	&\le\sum_t\left(\max_\ell q(t,\ell)\right)
	\sum_\ell|\psi_{t,\ell}\rangle\langle\psi_{t,\ell}|\\
	&=I_R\otimes
	\sum_t\left(\max_\ell q(t,\ell)\right)Q_t.
\end{aligned}
\] 
Hence, for any CPTP recovery map \(\mathcal R\),
\[
\begin{aligned}
	F_e(V,\mathcal R;P)
	&=\operatorname{Tr}\left[
	\Phi_k(\operatorname{id}_R\otimes\mathcal R)(\omega)
	\right]\\
	&\le\sum_t\left(\max_\ell q(t,\ell)\right)
	\operatorname{Tr}\left[
	\Phi_k(I_R\otimes\mathcal R(Q_t))
	\right]\\
	&=2^{-k}\sum_t\left(\max_\ell q(t,\ell)\right)
	\operatorname{Tr}(\mathcal R(Q_t))\\
	&=2^{-k}\sum_t\left(\max_\ell q(t,\ell)\right)
	\operatorname{Tr}(Q_t)\\
	&=\sum_t\max_\ell q(t,\ell),
\end{aligned}
\] 
where the last three steps follow from the maximally mixed marginals of \(\Phi_k\), the trace-preserving property of \(\mathcal R\), and \(\operatorname{rank}Q_t=2^k\), respectively. To show that this upper bound is attained, for each \(t\), choose \(\ell_t\in\arg\max_\ell q(t,\ell)\) and define the recovery\,\,map
\[
\mathcal R_\star(\rho)
=\sum_tV_{t,\ell_t}^\dagger\rho V_{t,\ell_t}.
\] 
The map \(\mathcal R_\star\) is CPTP since \(\sum_tV_{t,\ell_t}V_{t,\ell_t}^\dagger
=\sum_tQ_t=I_{\mathcal H_n}\).
By the definition of \(\mathcal R_\star\) and the orthogonality of the states \(|\psi_{t,\ell}\rangle\),
\[
\begin{aligned}
	F_e(V,\mathcal R_\star;P)
	&=\sum_{t',\ell'}q(t',\ell')
	\sum_t
	\left|
	\langle\Phi_k|
	(I_R\otimes V_{t,\ell_t}^\dagger)
	|\psi_{t',\ell'}\rangle
	\right|^2\\
	&=\sum_{t',\ell'}q(t',\ell')
	\sum_t
	\left|
	\langle\psi_{t,\ell_t}\mid\psi_{t',\ell'}\rangle
	\right|^2\\
	&=\sum_tq(t,\ell_t)\\
	&=\sum_t\max_\ell q(t,\ell).
\end{aligned}
\] 
This proves \eqref{3}. We next establish \eqref{4}. By the orthogonal decomposition of \(\omega\),
\[
\begin{aligned}
	H(\omega) =-\sum_{t,\ell}q(t,\ell)\log q(t,\ell) =H(T,L).
\end{aligned}
\] 
Moreover, since \(\operatorname{Tr}_R
\left(|\psi_{t,\ell}\rangle\langle\psi_{t,\ell}|\right)
=2^{-k}V_{t,\ell}V_{t,\ell}^\dagger
=2^{-k}Q_t\),
we have
\[
\begin{aligned}
	\mathcal N_P^{\otimes n}(\pi_S)
	&=\operatorname{Tr}_R(\omega)\\
	&=2^{-k}\sum_{t,\ell}q(t,\ell)Q_t\\
	&=2^{-k}\sum_t\Pr(T=t)Q_t.
\end{aligned}
\] 
Since the \(Q_t\) are mutually orthogonal projectors of rank \(2^k\), it follows that \(H(\mathcal N_P^{\otimes n}(\pi_S))
=k+H(T)\).
Consequently,
\[
\begin{aligned}
	I_c(\pi_S,\mathcal N_P^{\otimes n})
	&=H(\mathcal N_P^{\otimes n}(\pi_S))-H(\omega)\\
	&=k+H(T)-H(T,L)\\
	&=k-H(L\mid T).
\end{aligned}
\] 
By the definition of \(D_P(S)\), 
\[H(T)=H(E+S^\perp)=\dim S-D_P(S).\]
Furthermore, by the bijection between \((T,L)\) and \(E+S\),
\[
\begin{aligned}
	H(T,L)
	&=H(E+S)\\
	&=H(E)-H(E\mid E+S)\\
	&=nH(P)-K_P(S).
\end{aligned}
\]
Combining the above three identities yields
\[
\begin{aligned}
	I_c(\pi_S,\mathcal N_P^{\otimes n})
	&=k+\dim S-D_P(S)-nH(P)+K_P(S)\\
	&=n[1-H(P)]+K_P(S)-D_P(S),
\end{aligned}
\] 
where the last equality follows from \(k=n-\dim S\). This establishes \eqref{4} and completes the proof.
\section{Proofs for Section IV}
\subsection{Proof of Lemma IV.2}
Suppose first that \eqref{IV.1} holds. For every \(U\le G\), by the counting argument established in the proof of Theorem IV.1,
\[ 
	\|\mathbf1_U*P^\alpha\|_\beta^\beta
	 =|U|\|\Pi_UP^\alpha\|_\beta^\beta,\qquad
	\|\Pi_W\mathbf1_U\|_\beta^\beta
	 =|U|2^{(\beta-1)\dim(U\cap W)}. 
\] 
Substituting the two identities into \eqref{IV.1} with \(f=\mathbf1_U\) and cancelling the common term yield \eqref{IV.8}. To prove \eqref{IV.9}, fix \(v\in G\setminus\{0\}\) and put \(f_t=\mathbf1_{\{0\}}+t\mathbf1_{\{v\}}\) for \(t\ge0\). Then \(\|\Pi_Wf_t\|_\beta^\beta
=(1+t)^\beta \mathbf{1}_{\{v\in W\}}+(1+t^\beta)\mathbf{1}_{\{v\notin W\}}\), and thus by \eqref{IV.1},
\[ 
 \sum_{e\in G}
	\left[P(e)^\alpha+tP(e+v)^\alpha\right]^\beta \le
	(1+t)^{\beta m_v(W)}
	(1+t^\beta)^{1-m_v(W)}. 
\] 
Both sides equal one at \(t=0\). Comparing their right derivatives at \(t=0\) and using \(\alpha(\beta-1)=1-\alpha\), we obtain
\[ 
	\beta z_\alpha(P,v)
	 =\beta\sum_{e\in G}
	P(e)^{1-\alpha}P(e+v)^\alpha \le\beta m_v(W), 
\] 
where the equality follows by the change of variable \(e\mapsto e+v\). This establishes \eqref{IV.9}. Now suppose that \eqref{IV.2} holds. For every \(U\le G\), since \(P*u_{U^\perp}\) is uniform within each coset of \(U^\perp\), it follows that \(H(P*u_{U^\perp})
=2-\dim U+H(\Pi_{U^\perp}P)\). Moreover,
\(H(u_{U^\perp}*u_{W^\perp})
 =\dim(U^\perp+W^\perp) =2-\dim(U\cap W)\). Applying \eqref{IV.2} with \(\mu=u_{U^\perp}\) and substituting the two identities yield \eqref{IV.10}. Taking \(U=G\) and \(U=U_v\) in \eqref{IV.8} and \eqref{IV.10}, and noting that \(\frac{\beta}{\beta-1}
 \log\|\Pi_GP^\alpha\|_\beta
 =H_\alpha(P)\) and \(U_v^\perp=U_v\), we obtain \eqref{IV.11a} and \eqref{IV.11b}. We next show that, at \(\beta=2\), the norm comparison \eqref{IV.1} holds if and only if it holds for all subspace indicators \(f=\mathbf1_U\), \(U\le G\). For a nonzero nonnegative function \(f\) on \(G\), put \(s=\|f\|_2^2\) and define
\[
t_v\coloneqq\frac1s\sum_{e\in G}f(e)f(e+v),
\qquad
z_v\coloneqq z_{1/2}(P,v),\qquad v\in G\setminus\{0\}.
\] 
In what follows, sums indexed by \(v\) without an explicit range run over \(G\setminus\{0\}\). Expanding the squared norms gives
\[
\begin{aligned}
	\|f*\sqrt P\|_2^2
	&=s\left(1+\sum_vz_vt_v\right),\\
	\|\Pi_Uf\|_2^2
	&=\sum_{v\in U}\sum_{e\in G}f(e)f(e+v) =s\left(1+\sum_{v\in U\setminus\{0\}}t_v\right)
\end{aligned}
\] 
for every \(U\le G\). Thus, writing \(w_U=\Pr(W=U)\), the norm comparison at order two is equivalent to
\begin{equation}
1+\sum_vz_vt_v
\le
\prod_{U\in\mathcal U}
\left(
1+\sum_{v\in U\setminus\{0\}}t_v
\right)^{w_U}.
\label{IV.13}
\end{equation} 
The left-hand side is affine in \(\boldsymbol t\!=\!(t_v)_{v\in G\setminus\{0\}}\), whereas the right-hand side is concave in \(\boldsymbol t\ge\boldsymbol0\), since it is a weighted geometric mean of positive affine functions. Since \(f\) is nonnegative, \(t_v\ge0\). Moreover, for every \(v\in G\setminus\{0\}\),
\[ 
	0 \le
	\frac1s
	\left|\sum_{e\in G}f(e)(-1)^{[v,e]}\right|^2 =\frac1s
	\sum_{e,e'\in G}
	f(e)f(e')(-1)^{[v,e+e']} =1+2t_v-\sum_u t_u, 
\] 
where the last equality follows from \(U_v^\perp=U_v\). Putting \(b=\min_vt_v\), we obtain the convex representation
\[
\boldsymbol t=
\left(1-\sum_vt_v+2b\right)\boldsymbol0
+\sum_v(t_v-b)\boldsymbol e_v
+b\boldsymbol1,
\] 
where \(\boldsymbol e_v=(\mathbf1_{\{u=v\}} )_{u\in G\setminus\{0\}}\)   and \(\boldsymbol1=(1,1,1)\). All coefficients are nonnegative and sum to one. Hence,
\[
\boldsymbol t\in
\operatorname{conv}\left(
\{\boldsymbol0,\boldsymbol1\}
\cup\{\boldsymbol e_v:v\in G\setminus\{0\}\}
\right).
\] 
By concavity of the right-hand side and affinity of the left-hand side of \eqref{IV.13}, it suffices to verify \eqref{IV.13} at the above five vertices. Conversely, all five vertices are attained by subspace indicators, since for \(f=\mathbf1_U\), \(t_v=\mathbf1_{\{v\in U\}}\) for  \(v\in G\setminus\{0\}\). Hence, the norm comparison \eqref{IV.1} at \(\beta=2\) holds if and only if \eqref{IV.8} holds at \(\beta=2\), i.e.,
\begin{equation}
\log\|\Pi_U\sqrt P\|_2^2
\le\mathbb E[\dim(U\cap W)]
\qquad\forall U\le G.
\label{IV.14}
\end{equation} 
For \(U=\{0\}\), \eqref{IV.14} holds with equality. For \(U=U_v\) and \(U=G\), we have
\[ 
	\|\Pi_{U_v}\sqrt P\|_2^2 =1+z_{1/2}(P,v),\qquad
	\|\Pi_G\sqrt P\|_2^2 =\left(\sum_{e\in G}\sqrt{P(e)}\right)^2 =2^{H_{1/2}(P)}. 
\] 
Thus, the remaining four inequalities in \eqref{IV.14} are precisely \eqref{IV.12}. Finally, suppose that \eqref{IV.1} holds for some \(\beta>2\). Fix \(U\le G\), and for each coset \(c\in G/U\) with \(q_c=\sum_{e\in c}P(e)>0\), denote by \(P_c\) the conditional distribution of \(P\) on \(c\). By the coset-wise Rényi entropy identity used in the proof of Theorem IV.1, the monotonicity of Rényi entropy, and Jensen's inequality,
\[
\begin{aligned}
	\|\Pi_UP^{1/\beta}\|_\beta^\beta
	&=\sum_{c:q_c>0}
	q_c\,2^{(\beta-1)H_{1/\beta}(P_c)}\\
	&\ge
	\sum_{c:q_c>0}
	q_c\,2^{(\beta-1)H_{1/2}(P_c)}\\
	&\ge
	\left(
	\sum_{c:q_c>0}
	q_c\,2^{H_{1/2}(P_c)}
	\right)^{\beta-1}\\
	&=\|\Pi_U\sqrt P\|_2^{2(\beta-1)},
\end{aligned}
\] 
where the second inequality follows since \(\beta-1>1\). Hence, by \eqref{IV.8}, \(\log\|\Pi_U\sqrt P\|_2^2
\le
\frac{\beta}{\beta-1}
\log\|\Pi_UP^{1/\beta}\|_\beta \le\mathbb E[\dim(U\cap W)]\)  holds for every \(U\le G\), i.e., \eqref{IV.14} holds. This means that \eqref{IV.1} also holds at \(\beta=2\) with the same distribution of \(W\).
\subsection{Proof of Proposition IV.3}
Let \(E\sim P^{\otimes n}\) and \(N\sim\nu^{\otimes n}\) be independent. Since \(E+N\sim Q^{\otimes n}\), we have
\[
\begin{aligned}
	K_Q(S)
	&=H(E+N\mid E+N+S)\\
	&\ge H(E+N\mid E+N+S,N)\\
	&=H(E\mid E+S)\\
	&=K_P(S),\\
	D_Q(S)
	&=\dim S-H(E+N+S^\perp)\\
	&\le\dim S-H(E+N+S^\perp\mid N)\\
	&=\dim S-H(E+S^\perp)\\
	&=D_P(S),
\end{aligned}
\]
where the equalities follow since, for each fixed value of \(N\), adding \(N\) merely relabels the possible values of \(E\) and its\,\,cosets, and \(E\) is independent of \(N\). Now suppose that \(C_{\mathcal K}(Q)=1-H(Q)\). By Corollary III.3 and \eqref{IV.15}, \(K_P(S)\le K_Q(S)\le D_Q(S)\le D_P(S)\) for every \(n\ge1\) and every \(S\in\mathcal S_{\mathcal K}(n)\), which, by Corollary III.3, implies that \(C_{\mathcal K}(P)=1-H(P)\).
\section{Proofs for Section V}
\subsection{Proof of Lemma V.2}
Define \(\phi(s)=1-h((1-s)/2)\) for \(s\in[0,1]\). Its power-series expansion
\[
\phi(s)=\sum_{j\ge1}c_js^{2j},
\qquad
c_j\coloneqq \frac{1}{2j(2j-1)\ln2} 
\] 
converges absolutely and uniformly on \([0,1]\), with \(\sum_{j\ge1}c_j=\phi(1)=1\). Hence, for \(r,s\in[0,1]\),
\[
\begin{aligned}
	\phi(rs)-\phi(r)\phi(s)
	&=\sum_{i\ge1}c_ir^{2i}s^{2i}
	-\sum_{i,j\ge1}c_ic_jr^{2i}s^{2j}\\
	&=\frac12\sum_{i,j\ge1}
	c_ic_j(r^{2i}-r^{2j})(s^{2i}-s^{2j})\\
	&\ge0.
\end{aligned}
\] 
Let \(r=|1-2\mu(1)|\) and \(s=1-2t\). Since \(1-2(\mu*B_t)(1)
=(1-2\mu(1))(1-2t)\),
we have \(\phi(r) =1-H(\mu)\), \(\phi(s) =1-h(t)\) and \(\phi(rs) =1-H(\mu*B_t)\). Thus, \(1-H(\mu*B_t)
\ge[1-H(\mu)][1-h(t)]\),
which is equivalent to \eqref{V.5}.
\subsection{Proof of Lemma V.3}
For \(t=0\), we have \(\|f*B_0^\alpha\|_\beta=\|f\|_\beta\) and \(M_\beta(0)=0\). Since \(\|f\|_\beta\le\|f\|_1\),  \eqref{V.8} holds for every \(u\in[0,1]\). For \(t=1/2\), we have \(\|f*B_{1/2}^\alpha\|_\beta=\|f\|_1\) and \(M_\beta(1/2)=1\). Taking \(f\) to be a nonzero constant function shows that \(u=1\) is necessary, in which case the inequality holds with equality.  Hence, assume that \(0<t<1/2\). By homogeneity and symmetry, it suffices to consider functions \(f\) of the form \(f(0)=(1+s)/2\) and \(f(1)=(1-s)/2\), with \(s\in[0,1]\). Set
\[
A=(1-t)^\alpha,\qquad
B=t^\alpha,\qquad
\gamma=\frac{A-B}{A+B},
\] 
and define
\[
F(s)\coloneqq 
\ln\frac{(1+s)^\beta+(1-s)^\beta}{2},\qquad s\in[0,1].
\]
Since \(\|f\|_1=1\), we have \(\|f\|_\beta^\beta
=2^{1-\beta}\exp(F(s))\) and  \(\|f*B_t^\alpha\|_\beta^\beta
=2^{1-\beta}(A+B)^\beta
\exp(F(\gamma s))\). Define
\[
g(s)\coloneqq(1-u)F(s)-F(\gamma s).
\] 
Taking the logarithms of the \(\beta\)th powers in \eqref{V.8}, we see that \eqref{V.8} is equivalent to
\[
g(s)\ge\beta\ln(A+B)-u(\beta-1)\ln2.
\] 
On the other hand, since \(A^\beta+B^\beta=1\), we have
\[
\begin{aligned}
	F(1)&=(\beta-1)\ln2,\\
	F(\gamma)
	&=\ln\frac{(2A)^\beta+(2B)^\beta}
	{2(A+B)^\beta} =(\beta-1)\ln2-\beta\ln(A+B).
\end{aligned}
\] 
Hence, \(g(1)=\beta\ln(A+B)-u(\beta-1)\ln2\)  and \eqref{V.8} is equivalent to
\begin{equation}
	g(s)\ge g(1),
	\qquad s\in[0,1].
	\label{V.9}
\end{equation} 
We first establish the necessity of \(u\ge M_\beta(t)\). Since \(F(0)=0\) and \(\beta\ln(A+B)
=(\beta-1)H_\alpha(B_t)\ln2\),
we have \(g(0)-g(1)
=(\beta-1)[u-H_\alpha(B_t)]\ln2\). Thus, \(g(0)\ge g(1)\) holds if and only if
\begin{equation}
	u\ge H_\alpha(B_t).
	\label{V.10}
\end{equation}
Moreover,   by   differentiation
\[
F'(s)=
\beta
\frac{(1+s)^{\beta-1}-(1-s)^{\beta-1}}
{(1+s)^\beta+(1-s)^\beta}.
\] 
In particular, \(F'(1^-)=\beta/2\). Using \(1+\gamma=2A/(A+B)\), \(1-\gamma=2B/(A+B)\), and \(A^\beta+B^\beta=1\), we obtain
\[
\begin{aligned}
	\gamma F'(\gamma)
	&=\frac{\beta}{2}
	(A-B)(A^{\beta-1}-B^{\beta-1})\\
	&=\frac{\beta}{2}
	\big[1-AB^{\beta-1}-BA^{\beta-1}\big]\\
	&=\frac{\beta}{2}[1-z_\alpha(t)],
\end{aligned}
\] 
where the last equality follows from \(\alpha(\beta-1)=1-\alpha\). Consequently,
\[
\begin{aligned}
	g'(1^-)
	=(1-u)F'(1^-)-\gamma F'(\gamma) =\frac{\beta}{2}[z_\alpha(t)-u].
\end{aligned}
\] 
Since \eqref{V.9} requires \(g'(1^-)\le0\), we also have
\begin{equation}
	u\ge z_\alpha(t).
	\label{V.11}
\end{equation}
Combining \eqref{V.10} and \eqref{V.11} establishes the necessity of \(u\ge M_\beta(t)\). For sufficiency, suppose that \(u\ge M_\beta(t)\). Equivalently,
\begin{equation}
	g(0)\ge g(1),
	\qquad
	g'(1^-)\le0.
	\label{V.12}
\end{equation} 
We show that the  two endpoint conditions suffice to establish \eqref{V.9}. Let \(q=\beta-1\in(0,1]\) and define
\begin{equation} 
		C(z) \coloneqq
		q\sqrt z\,\coth\left(
		q\operatorname{arctanh}\sqrt z
		\right),\qquad
		D(z) \coloneqq C(z)+qz  \notag
\end{equation} 
for \(z\in(0,1)\). The function \(C\) extends continuously to \([0,1]\), with \(C(0)=1\) and \(C(1)=q\). Since \(C(z)>0\) on \([0,1]\), we also have \(D(z)>0\) on \([0,1]\). The function \(C\) admits a power-series expansion
\[
C(z)=1+\sum_{j\ge1}c_jz^j,
\qquad |z|<1.
\] 
Indeed, \(qs\coth(q\operatorname{arctanh}s)\) is an even analytic function for \(|s|<1\), with a removable singularity at \(s=0\). To see that there are no other singularities, note that \(|\operatorname{Im}(\operatorname{arctanh}s)|<\pi/4\) for \(|s|<1\) and \(0<q\le1\). By direct differentiation,
\[
2z(1-z)C'(z)
=(1-z)C(z)-C(z)^2+q^2z.
\] 
Comparing the coefficients of \(z^j\) on both sides, we obtain \(c_1=-\frac{1-q^2}{3}\) and, for \(j\ge2\),
\[
(2j+1)c_j
=(2j-3)c_{j-1}
-\sum_{i=1}^{j-1}c_ic_{j-i}.
\] 
Since \(0<q\le1\), by induction, \(c_j\le0\) for every \(j\ge1\). Consequently,
\begin{equation}
	D(z)=1+(q+c_1)z+\sum_{j\ge2}c_jz^j,
	\qquad c_j\le0.
	\label{V.14}
\end{equation}
In particular, \(D''(z)\le0\) for \(z\in(0,1)\). 
On the other hand, writing \(q=\beta-1\) in the expression for \(F'(s)\), we obtain
\begin{equation}
	F'(s)
	=\frac{\beta}
	{\displaystyle
		\tfrac{(1+s)^q+(1-s)^q}
		{(1+s)^q-(1-s)^q}+s} =\frac{\beta}
	{\coth(q\operatorname{arctanh}s)+s} =\frac{\beta qs}{D(s^2)} \notag
\end{equation}
for \(s\in(0,1)\). Thus, putting \(\eta=\gamma^2\), we have
\[ 
g'(s) =(1-u)F'(s)-\gamma F'(\gamma s) =\frac{\beta qs[(1-u)D(\eta s^2)-\eta D(s^2)]}
{D(s^2)D(\eta s^2)}. 
\] 
Since \(D>0\), the sign of \(g'(s)\) is determined by \(J(z)\coloneqq(1-u)D(\eta z)-\eta D(z)\), where \(z=s^2\). By \eqref{V.14},
\[
J''(z)
=\sum_{j\ge2}j(j-1)c_j
[(1-u)\eta^j-\eta]z^{j-2}.
\] 
Since \(0\le u\le1\), \(0<\eta<1\), and \(c_j\le0\), each summand is nonnegative. Thus, \(J''(z)\ge0\) for \(z\in(0,1)\), and by continuity, \(J\) is convex on \([0,1]\). By \eqref{V.12}, we have \(J(1)
=\frac{D(1)D(\eta)}{\beta q}g'(1^-)
\le0\). Since \(J\) is continuous and convex on \([0,1]\) and \(J(1)\le0\), its sublevel set \(\{z\in[0,1]:J(z)\le0\}\)  is a closed interval of the form \([z_0,1]\) for some \(z_0\in[0,1]\). Hence, \(g\) is nondecreasing on \([0,\sqrt{z_0}]\) and nonincreasing on \([\sqrt{z_0},1]\). Together with the endpoint condition \(g(0)\ge g(1)\), this gives \[
\min_{s\in[0,1]}g(s)
=\min\{g(0),g(1)\}
=g(1).
\] 
This establishes   \eqref{V.9} and completes the proof.
\section{Proofs for Section VI}
\subsection{Proof of Lemma VI.2}
By construction, \(w_0+3w_1+w_G=1\). Since the two binary components of an error with distribution \(P_p\) both have entropy \(h_p\), their mutual information is \(w_1=2h_p-H_p\ge0\). Moreover,
\[
\begin{aligned}
	w_0'(p)&=2\log\frac{6(1-p)}{3-2p}>0,\\
	w_G'(p)&=\log\frac{12p(1-p)}{(3-2p)^2}<0
\end{aligned}
\] 
for \(0<p<3/4\). Together with \(w_0(0)=w_G(3/4)=0\), this gives \(w_0,w_1,w_G\ge0\), so the weights in \eqref{VI.4} define a probability distribution. It suffices to prove \eqref{VI.6} for \(0<p<3/4\), since the endpoints follow by continuity. Put \(\lambda=1-4p/3\in(0,1)\). Since \(P_p=\lambda\delta_0+(1-\lambda)u_G\),
\[
\mu*P_p=\lambda\mu+(1-\lambda)u_G.
\] 
Moreover, for every \(v\in G\setminus\{0\}\),
\[
H(\mu*u_{U_v})=1+H(\Pi_{U_v}\mu).
\] 
Using \(G^\perp=\{0\}\), \(U_v^\perp=U_v\), and \(2w_0+3w_1=H_p\), we see that \eqref{VI.6} is equivalent to
\begin{equation}
\mathcal F(\mu)\coloneqq 
H_p-H(\mu*P_p)+w_GH(\mu) +w_1\sum_{v\in G\setminus\{0\}}
H(\Pi_{U_v}\mu)
\ge0. 
\label{A.1}
\end{equation} 
We first show that every minimizer of \(\mathcal F\) is uniform on its support and then compare the four possible support sizes.
\subsubsection{Reduction to uniform distributions on supports}
Suppose that \(\mu=(a+s,a-s,y,z)\) has two \textit{unequal positive} masses, where \(0<s<a\) and \(2a+y+z=1\). Keeping \(a,y,z\) fixed, we define
\[
\varphi(s)\coloneqq\mathcal F(a+s,a-s,y,z).
\] 
The three one-dimensional quotients of \(G\) correspond to the three partitions of its four elements into two pairs. Thus,
\[ 
	\sum_{v\in G\setminus\{0\}}H(\Pi_{U_v}\mu)
 =h(2a)+h(a+y+s) +h(a+y-s). 
\] 
Set \(b=a+p/(3\lambda)\). The two varying masses of \(\mu*P_p\) are \(\lambda(b+s)\) and \(\lambda(b-s)\). Consequently,
\[
\begin{aligned}
	\frac{\ln2}{2}\varphi'(s)
	={}&\lambda\operatorname{arctanh}(s/b)
	-w_G\operatorname{arctanh}(s/a)\\
	&-w_1\operatorname{arctanh}\left(\frac{s}{a+y}\right)\\
	&-w_1\operatorname{arctanh}\left(\frac{s}{a+z}\right).
\end{aligned}
\] 
Expanding the inverse hyperbolic tangents into their power series gives
\begin{equation}
\frac{\ln2}{2}\varphi'(s)
=
\sum_{j\ge1:j\,{\rm odd}}
\frac{\lambda-L(j)}{jb^j}s^j,
\label{A.2}
\end{equation} 
where
\[
L(j)\coloneqq
w_G\left(\frac ba\right)^j
+w_1\left(\frac b{a+y}\right)^j
+w_1\left(\frac b{a+z}\right)^j.
\] 
The series in \eqref{A.2} converges absolutely for \(0<s<a\). We next examine the signs of its coefficients. The function \(L\) is convex on \([0,\infty)\). Moreover, since \(h(t)>2t\) for \(0<t<1/2\),
\[
\begin{aligned}
	H_p-h_p
	&=\frac{2p}{3}
	+\left(1-\frac{2p}{3}\right)
	h\left(\frac{p}{3-2p}\right)\\
	&>\frac{2p}{3}
	+\left(1-\frac{2p}{3}\right)
	\frac{2p}{3-2p}\\
	&=\frac{4p}{3}.
\end{aligned}
\] 
Hence, \(L(0)=w_G+2w_1
=1+h_p-H_p<\lambda\). Furthermore, \(L(j)\to\infty\) as \(j\to\infty\), since \(w_G>0\) and \(b/a>1\). By convexity, the set \(\{j\ge0:L(j)\le\lambda\}\) is a bounded interval containing zero. Therefore, the coefficients in \eqref{A.2} change sign at most once, from nonnegative to negative. If all the coefficients are negative, then \(\varphi'(s)<0\) for every \(s\in(0,a)\). Otherwise, let \(j_0\) be the largest odd integer satisfying \(L(j_0)\le\lambda\). By \eqref{A.2},
\[
\frac{\ln2}{2}s^{-j_0}\varphi'(s)
=
\sum_{j\ge1:j\,{\rm odd}}
\frac{\lambda-L(j)}{jb^j}s^{j-j_0}.
\] 
For \(j\le j_0\), the coefficients are nonnegative and the exponents are nonpositive, whereas for \(j>j_0\), the coefficients are negative and the exponents are positive. Hence, every term is nonincreasing in \(s\), and the terms with \(j>j_0\) are strictly decreasing. By absolute convergence, \(s^{-j_0}\varphi'(s)\) is strictly decreasing on \((0,a)\). Thus, \(\varphi'(s)\) can change sign only from positive to negative, and any stationary point in \((0,a)\) is a strict local maximum. Since \(\mathcal F\) is continuous on the probability simplex, it attains a minimum. The preceding argument shows that a minimizer cannot have two unequal positive masses. Therefore, every minimizer of \(\mathcal F\) is a uniform distribution on its support.
 
\subsubsection{Comparison of support sizes}
For uniform distributions on subsets of \(G\) of cardinalities \(1,2,\) and \(4\), respectively, direct substitution into \eqref{A.1} gives
\[
\begin{aligned}
	\mathcal F(\delta_e)&=H_p-H_p=0,\\
	\mathcal F(u_{e+U_v})
	&=H_p-(1+h_p)+w_G+2w_1=0,\\
	\mathcal F(u_G)
	&=H_p-2+2w_G+3w_1=0.
\end{aligned}
\] 
Here \(u_{e+U_v}\) denotes the uniform distribution on the coset \(e+U_v\). For a uniform distribution \(\mu\) on three points, put \(l=\log3\). Then \(H(\mu) =l\), \(H(\mu*P_p) =h(p/3)+(1-p/3)l\), and
\[ 
	\sum_{v\in G\setminus\{0\}}H(\Pi_{U_v}\mu)
 =3h(1/3)=3l-2.
\] 
Substituting these identities and the expressions for \(w_1,w_G\) into \eqref{A.1}, we obtain
\[ 
	\mathcal F(\mu)=\mathcal F_3(p)
	\coloneqq (3l-4)h_p+(3-2l)H_p -h(p/3)+(p/3)l. 
\] 
Differentiating twice gives
\[
\mathcal F_3''(p)
=
\frac{6l-10+(4-2l)p}
{(\ln2)(3-2p)(1-p)(3-p)}.
\] 
The numerator is strictly increasing in \(p\), negative at \(p=0\), and positive at \(p=3/4\). Thus, there exists a unique \(p_0\in(0,3/4)\) such that \(\mathcal F_3\) is strictly concave on \((0,p_0)\) and strictly convex on \((p_0,3/4)\). Moreover, direct evaluation gives
\[
\mathcal F_3(0)
=\mathcal F_3(3/4)
=\mathcal F_3'(3/4)=0.
\]
Then, by strict convexity,
\[ 
	\mathcal F_3(p) >\mathcal F_3(3/4)
	+(p-3/4)\mathcal F_3'(3/4) =0,
	\qquad p_0\le p<3/4, 
\] 
and by concavity,
\[ 
	\mathcal F_3(p) \ge
	\left(1-\frac p{p_0}\right)\mathcal F_3(0)
	+\frac p{p_0}\mathcal F_3(p_0) =\frac p{p_0}\mathcal F_3(p_0)>0,
	\qquad 0<p<p_0. 
\]
So \(\mathcal F_3(p)>0\) for every \(0<p<3/4\). Since every minimizer of \(\mathcal F\) is uniform on its support, the above comparisons establish \(\min_{\mu\in\mathcal P(G)}\mathcal F(\mu)=0\). This proves \eqref{A.1} and hence \eqref{VI.6}.

\subsection{Proof of Lemma VI.3}
The following lemma will be used to reduce the norm comparison to a scalar inequality.
\begin{lemma}\label{lem:fixed_second_moment}
Let \(1<\beta\le27/17\), \(c>0\), and \(w>(1+3c)^{-(3-\beta/9)}\). For a probability vector \(x=(x_1,x_2,x_3,x_4)\), define
\[
\mathcal L(x)\coloneqq
w\ln\sum_{i=1}^4x_i^\beta
-\ln\sum_{i=1}^4(x_i+c)^\beta.
\] 
For every fixed \(\rho\in[1/4,1]\), the minimum of \(\mathcal L(x)\) subject to \(\sum_i x_i^2=\rho\) is attained, uniquely up to permutation, at
\begin{equation}
x_r=\frac14(1+3r,1-r,1-r,1-r),
\qquad
r=\sqrt{\frac{4\rho-1}{3}}.
\label{B.1}
\end{equation}
\end{lemma}
\begin{proof}
Put \(q=\beta-1\) and \(\kappa=3-\beta\). We first establish a bound on second divided differences and then use it to characterize the minimizer. For three distinct positive numbers \(y_1,y_2,y_3\), denote the second divided difference of a  function \(\varphi\) by
\[
\varphi[y_1,y_2,y_3]
\coloneqq
\sum_{i=1}^3
\frac{\varphi(y_i)}
{\prod_{j\ne i}(y_i-y_j)}.
\] 
Repeated positive arguments are interpreted by continuity. For \(y=(y_1,y_2,y_3)\), define
\[
\Delta_q(y)\coloneqq-[t^q][y_1,y_2,y_3].
\] 
Let \(\xi=(\xi_1,\xi_2,\xi_3)\) be uniformly distributed on the probability simplex in \(\mathbb R^3\), and set \(Y=\sum_i\xi_i y_i\). Then
\begin{equation}
\Delta_q(y) =\frac{q(1-q)}2\mathbb E[Y^{-\kappa}] =C_q\int_0^\infty
\frac{t^q}{(t+y_1)(t+y_2)(t+y_3)}
\,\mathrm dt, 
\label{B.2}
\end{equation} 
where \(C_q^{-1}=\int_0^\infty\frac{t^{q-1}}{1+t}\,\mathrm dt\).
The first identity follows from the integral formula \(\varphi[y_1,y_2,y_3]
=\frac12\mathbb E[\varphi''(Y)]\)
for second divided differences, obtained by applying the fundamental theorem of calculus twice. For the second identity, note that
\[ 
s^q =C_q\int_0^\infty\frac{s\,t^{q-1}}{s+t}\,\mathrm dt,\qquad
\left[\frac{s}{s+t}\right][y_1,y_2,y_3]
 =-\frac{t}{(t+y_1)(t+y_2)(t+y_3)}.
\] 
Taking the second divided difference under the integral establishes the second identity in \eqref{B.2}. In particular, \(\Delta_q(y)>0\). Let \(m=(y_1+y_2+y_3)/3\) and \(g=(y_1y_2y_3)^{1/3}\). We establish the inequalities
\begin{equation}
\frac{\sum_i y_i^{\beta-1}}{\sum_i y_i^\beta}
\ge\frac{8g}{9m^2},
\qquad
\frac{\mathbb E[Y^{-\kappa-1}]}
{\mathbb E[Y^{-\kappa}]}
\ge\frac1g.
\label{B.3}
\end{equation}
By log-convexity of moments, the first ratio is nonincreasing in \(\beta\), while the second is nondecreasing in \(\kappa\). Since \(\beta\le5/3\) and \(\kappa\ge4/3\), it suffices to establish the respective inequalities at \(\beta=5/3\) and \(\kappa=4/3\). Write \(y=(a^3,b^3,d^3)\), and set
\[
s_j=a^j+b^j+d^j,\qquad
e_2=ab+bd+da,\qquad e_3=abd.
\] 
Since \(m=s_3/3\) and \(g=e_3\), the first inequality in \eqref{B.3} at \(\beta=5/3\) is equivalent to \(s_2s_3^2\ge8e_3s_5\). This follows since 
\[ 
	s_2s_3^2-8e_3s_5
	= s_2(s_3-4e_3)^2 +8e_3\big[a^3(b-d)^2+b^3(d-a)^2 +d^3(a-b)^2\big]
	\ge0. 
\] 
For the second inequality, factoring the differences of cubes gives the first divided differences
\[
\begin{aligned}
	[t^{2/3}][a^3,b^3]
	&=\frac{a+b}{a^2+ab+b^2},\\
	[t^{-1/3}][a^3,b^3]
	&=-\frac1{ab(a^2+ab+b^2)}.
\end{aligned}
\] 
Put \(Q=(a^2+ab+b^2)(b^2+bd+d^2)(d^2+da+a^2)\).
Taking another divided difference gives
\[
\begin{aligned}
	[t^{2/3}][a^3,b^3,d^3]&=-\frac{e_2}{Q},\\
	[t^{-1/3}][a^3,b^3,d^3]
	&=\frac{s_2+e_2}{e_3Q}.
\end{aligned}
\] 
Using the integral formula for second divided differences gives \(\mathbb E[Y^{-4/3}]= 9e_2/Q \) and \(\mathbb E[Y^{-7/3}]=9(s_2+e_2) /(2e_3Q)\). 
Thus,
\[
\frac{\mathbb E[Y^{-7/3}]}
{\mathbb E[Y^{-4/3}]}
=
\frac{s_2+e_2}{2e_2e_3}
\ge\frac1{e_3}
=\frac1g,
\] 
where the inequality follows from \(s_2\ge e_2\). This establishes \eqref{B.3}. We next use \eqref{B.3} to compare \(\Delta_q(y)\) and \(\Delta_q(y+c\mathbf1)\), where \(\mathbf1=(1,1,1)\). Define \(A(y)\coloneqq {\sum_i y_i^\beta/\Delta_q(y)}\). For \(\tau\ge0\), let
\[
g_\tau=\left[\prod_i(y_i+\tau)\right]^{1/3},
\qquad
t_\tau=\frac{g_\tau}{m+\tau}\in(0,1].
\]
By \eqref{B.2},
\[
A(y+\tau\mathbf1)
=
\frac{2\sum_i(y_i+\tau)^\beta}
{q(1-q)\mathbb E[(Y+\tau)^{-\kappa}]}.
\] 
Taking logarithms, differentiating, and applying \eqref{B.3} to \(y+\tau\mathbf1\), we obtain
\[
\begin{aligned}
	\frac{\mathrm d}{\mathrm d\tau}
	\ln A(y+\tau\mathbf1)
	={}&
	\beta\frac{\sum_i(y_i+\tau)^{\beta-1}}
	{\sum_i(y_i+\tau)^\beta} +\kappa
	\frac{\mathbb E[(Y+\tau)^{-\kappa-1}]}
	{\mathbb E[(Y+\tau)^{-\kappa}]}\\
	\ge{}&
	\frac{8\beta g_\tau}{9(m+\tau)^2}
	+\frac{\kappa}{g_\tau}\\
	={}&\frac1{m+\tau}
	\left(\frac{8\beta}{9}t_\tau+\frac{\kappa}{t_\tau}\right)\\
	\ge{}&\frac{3-\beta/9}{m+\tau}.
\end{aligned}
\] 
The last inequality follows from \(t_\tau\in(0,1]\) and \(\kappa=3-\beta\ge8\beta/9\) for \(\beta\le27/17\), since
\[
\begin{aligned}
	\frac{8\beta}{9}t_\tau+\frac{\kappa}{t_\tau}
	-\left(3-\frac{\beta}{9}\right)
	=(1-t_\tau)
	\left(\frac{\kappa}{t_\tau}-\frac{8\beta}{9}\right)
	\ge0.
\end{aligned}
\] 
Integrating over \(\tau\in[0,c]\) gives
\begin{equation}
\frac{A(y)}{A(y+c\mathbf1)}
\le(1+c/m)^{-(3-\beta/9)}.
\label{B.4}
\end{equation}
Define \(R_q(y;c)\coloneqq
 \Delta_q(y+c\mathbf1)/\Delta_q(y)\).
By \eqref{B.2} and a change of integration variable,
\[
R_q(y;c)
=
\frac{\displaystyle\int_c^\infty
	\frac{(t-c)^q}{\prod_i(t+y_i)}\,\mathrm dt}
{\displaystyle\int_0^\infty
	\frac{t^q}{\prod_i(t+y_i)}\,\mathrm dt}.
\] 
Thus, \(R_q(y;c)\) is the expectation of the nondecreasing function \(t\mapsto (\max\{1-c/t,0\} )^q\) for \(t>0\)
under the probability measure with density proportional to \(t^q/\prod_i(t+y_i)\).  Increasing \(y_i\) to \(y_i'\ge y_i\) changes this density by a factor proportional to \((t+y_i)/(t+y_i')\), which is also nondecreasing in \(t\). Since two nondecreasing functions have nonnegative covariance under any common probability law, it follows that \(R_q(y;c)\) is nondecreasing in each coordinate of \(y\). Let \(x=(x_1,x_2,x_3,x_4)\) be a positive probability vector, and put
\[
L=\sum_{i=1}^4x_i^\beta,
\qquad
L_c=\sum_{i=1}^4(x_i+c)^\beta.
\] 
Let \(y\) consist of the three largest coordinates of \(x\). For any triple \(a=(a_1,a_2,a_3)\) of distinct coordinate positions of \(x\), its ordered coordinates are bounded above by those of \(y\). Hence, \(R_q(a;c)\le R_q(y;c)\).
Moreover, 
\[
\frac{L}{L_c}
=
\sum_{i=1}^4
\frac{(x_i+c)^\beta}{L_c}
\left(\frac{x_i}{x_i+c}\right)^\beta.
\] 
Since \(t\mapsto(t/(t+c))^\beta\) is increasing, deleting the smallest coordinate cannot decrease this weighted average. Thus,
\[
\frac{L}{L_c}
\le
\frac{\sum_i y_i^\beta}{\sum_i(y_i+c)^\beta}.
\] 
Combining the above inequalities with \eqref{B.4} and \(m\le1/3\), we obtain
\begin{equation}
\begin{aligned}
	\frac{L}{L_c}R_q(a;c)
	&\le
	\frac{\sum_i y_i^\beta}{\sum_i(y_i+c)^\beta}
	R_q(y;c)\\
	&=\frac{A(y)}{A(y+c\mathbf1)}\\
	&\le(1+c/m)^{-(3-\beta/9)}\\
	&\le(1+3c)^{-(3-\beta/9)}
	<w.
\end{aligned}
\label{B.5}
\end{equation}
For fixed \(x\), define
\[
\psi_x(t)\coloneqq
\frac{wt^{\beta-1}}{L}
-\frac{(t+c)^{\beta-1}}{L_c}.
\] 
Then \(\partial\mathcal L(x)/\partial x_i=\beta\psi_x(x_i)\). Moreover, by the definition of \(\Delta_q\) and \eqref{B.5},
\begin{equation}
\begin{aligned}
	\psi_x[a_1,a_2,a_3]
	&=-\frac{w\Delta_q(a)}{L}
	+\frac{\Delta_q(a+c\mathbf1)}{L_c}\\
	&=-\frac{\Delta_q(a)}{L}
	\left[w-\frac{L}{L_c}R_q(a;c)\right]\\
	&<0.
\end{aligned}
\label{B.6}
\end{equation}
By approximating \(x\) with positive probability vectors and using continuity, the bound in \eqref{B.5} extends to nonnegative probability vectors \(x\) whenever the three selected coordinates are positive. Since the upper bound \((1+3c)^{-(3-\beta/9)}\) in \eqref{B.5} is strictly smaller than \(w\), the strict inequality in \eqref{B.6} continues to hold in this case.

By compactness and continuity, a minimizer of \(\mathcal L\) subject to the prescribed constraint exists. Let \(x\) be such a minimizer and \(M\) one of its largest coordinates. Suppose that the other three coordinates are not all equal. Choose two of them with values \(a>b\ge0\), so that \(M\ge a>b\ge0\). We construct a variation \(x(\varepsilon)\) by replacing \(M,a,b\) with \(M_\varepsilon=M+\varepsilon,a_\varepsilon,b_\varepsilon\), respectively, while keeping the remaining coordinate unchanged. To preserve the constraints, we require
\[
\begin{aligned}
	M_\varepsilon+a_\varepsilon+b_\varepsilon
	&=M+a+b,\\
	M_\varepsilon^2+a_\varepsilon^2+b_\varepsilon^2
	&=M^2+a^2+b^2.
\end{aligned}
\]
Since
\[
\det
\begin{pmatrix}
	1&1\\
	2a&2b
\end{pmatrix}
=2(b-a)\ne0,
\]
by the implicit function theorem, there are continuously differentiable functions \(a_\varepsilon,b_\varepsilon\) in a neighborhood of \(\varepsilon=0\), with \(a_0=a\) and \(b_0=b\). Differentiating the two constraints with respect to \(\varepsilon\), we obtain 
\[
1+a_\varepsilon'+b_\varepsilon'=0,
\qquad
M_\varepsilon+a_\varepsilon a_\varepsilon'
+b_\varepsilon b_\varepsilon'=0.
\]
This gives
\[
a_\varepsilon'
=-\frac{M_\varepsilon-b_\varepsilon}
{a_\varepsilon-b_\varepsilon},
\qquad
b_\varepsilon'
=\frac{M_\varepsilon-a_\varepsilon}
{a_\varepsilon-b_\varepsilon}.
\] 
By continuity, \(a_\varepsilon'<0\) for all sufficiently small \(\varepsilon\ge0\). Thus, for sufficiently small \(\varepsilon>0\), \(M_\varepsilon>M\ge a>a_\varepsilon\), and thus \(b_\varepsilon'>0\). This implies that \(b_\varepsilon>b\ge0\) for all sufficiently small \(\varepsilon>0\), so the variation remains feasible with \(M_\varepsilon>a_\varepsilon>b_\varepsilon>0\). By the chain rule,
\[
\begin{aligned}
	\frac1\beta\frac{\mathrm d}{\mathrm d\varepsilon}
	\mathcal L(x(\varepsilon))
	&= \psi_{x(\varepsilon)}(M_\varepsilon) -\frac{M_\varepsilon-b_\varepsilon}
	{a_\varepsilon-b_\varepsilon}
	\psi_{x(\varepsilon)}(a_\varepsilon) +\frac{M_\varepsilon-a_\varepsilon}
	{a_\varepsilon-b_\varepsilon}
	\psi_{x(\varepsilon)}(b_\varepsilon)\\
	&=  (M_\varepsilon-a_\varepsilon)
	(M_\varepsilon-b_\varepsilon) \cdot
	\psi_{x(\varepsilon)}
	[M_\varepsilon,a_\varepsilon,b_\varepsilon] < 0,
\end{aligned}
\] 
where the last inequality follows from \eqref{B.6}. Since \(x(0)=x\), this contradicts the minimality of \(x\). Therefore, the three coordinates other than \(M\) must be equal. Writing \(x=(M,s,s,s)\) up to permutation, with \(M\ge s\), the constraints
\[
M+3s=1,\qquad M^2+3s^2=\rho
\] 
uniquely determine
\[
M=\frac{1+3r}{4},\qquad
s=\frac{1-r}{4},
\qquad
r=\sqrt{\frac{4\rho-1}{3}}.
\] 
This establishes \eqref{B.1}, including uniqueness up to permutation.
\end{proof}

For a continuous function \(f\) on \([0,1]\) with a finite left derivative at \(1\), let \(\mathcal Hf\) denote the unique polynomial of degree at most two satisfying
\[
\mathcal Hf(0)=f(0),\qquad
\mathcal Hf(1)=f(1),\qquad
(\mathcal Hf)'(1)=f'(1).
\] 
In particular, if \(f(0)=0\), then
\[
\mathcal Hf(z)
=[2f(1)-f'(1)]z+[f'(1)-f(1)]z^2.
\] 
Define the normalized interpolation remainder by
\begin{equation}
J_f(z)\coloneqq
\frac{f(z)-\mathcal Hf(z)}{z(1-z)^2},
\qquad z\in(0,1).
\label{C.1}
\end{equation}
\begin{lemma} \label{lem:interpolation_remainder}
Let \(1<\beta<2\), and define, for \(z\in[0,1]\),
\[
\begin{aligned}
	b_\beta(z)&\coloneqq
	\ln\frac{(1+\sqrt z)^\beta+(1-\sqrt z)^\beta}{2},\\
	f_\beta(z)&\coloneqq
	\ln\frac{(1+3\sqrt z)^\beta+3(1-\sqrt z)^\beta}{4}.
\end{aligned}
\] 
Then
\begin{equation}
b_\beta(z)\ge\ell z+dz^2,
\qquad z\in[0,1],
\label{C.2}
\end{equation}
where \(\ell=2(\beta-1)\ln2- {\beta/4}\) and \(d=\beta/4-(\beta-1)\ln2\).  Moreover, writing \(f=f_\beta\) and \(f_\eta(z)=f(\eta z)\), the remainder \(J_{f_\eta}(z)\) is convex in \(z\in(0,1)\) for every \(\eta\in(0,1]\) and is nondecreasing in \(\eta\).
\end{lemma}
 \begin{proof}
 We first establish \eqref{C.2} using the properties of the auxiliary function \(D\) introduced in the proof of Lemma V.3. Recall that, for \(q=\beta-1\), \(D(z)=q\sqrt z\,\coth\left(
 q\operatorname{arctanh}\sqrt z
 \right)+qz\)
 satisfies \(D(z)>0\) and \(D''(z)\le0\) for \(z\in(0,1)\). By the derivative identity established therein, \(b_\beta'(z)= \beta q/(2D(z))\). Hence,
 \[
 b_\beta'''(z)
 =
 \frac{\beta q}{2}
 \frac{2D'(z)^2-D(z)D''(z)}{D(z)^3}
 \ge0.
 \] 
 For any fixed \(z\in(0,1)\), define
 \[
 R(s)\coloneqq
 b_\beta(s)-\mathcal Hb_\beta(s)
 -J_{b_\beta}(z)s(1-s)^2.
 \] 
 By the interpolation conditions and \eqref{C.1}, we have \(R(0)=R(z)=R(1)=R'(1)=0\). Since \(b_\beta\) is continuously differentiable on \([0,1]\) and three times differentiable on \((0,1)\), repeated application of Rolle's theorem gives \(R'''(\xi)=0\) for some \(\xi\in(0,1)\). Thus, \(6J_{b_\beta}(z)=b_\beta'''(\xi)\ge0\)
 and hence \(b_\beta(z)-\mathcal Hb_\beta(z)
 =z(1-z)^2J_{b_\beta}(z)\ge0\).
 Since \(b_\beta(0)=0\), \(b_\beta(1)=(\beta-1)\ln2\), and \(b_\beta'(1)=\beta/4\), we have
 \[ 
 	\mathcal Hb_\beta(z)
 	= \left[2(\beta-1)\ln2-\frac{\beta}{4}\right]z +\left[\frac{\beta}{4}-(\beta-1)\ln2\right]z^2 
 	= \ell z+dz^2. 
 \] 
 This establishes \eqref{C.2}, including the endpoints by continuity.  We next establish the convexity and monotonicity of \(J_{f_\eta}\) through a positive integral representation. Define
 \[
 A_\beta(r)\coloneqq
 \frac{(1+3r)^\beta+3(1-r)^\beta}{4},
 \] 
 where the complex powers are taken on their principal branches. For \(y>0\), put
 \[
 G_y(a)\coloneqq\operatorname{Im}(a+\mathrm iy)^\beta,
 \qquad a\in\mathbb R.
 \] 
 Since \(0<\beta-1<1\), \(G_y'(a)
 =\beta\operatorname{Im}(a+\mathrm iy)^{\beta-1}>0\). Thus, \(G_y(a)\) is strictly increasing in \(a\). Moreover, the function\,\,\(g(y)\coloneqq G_y(1)\) satisfies \(g(0)=0\) and
 \[
 g''(y)
 =-\beta(\beta-1)
 \operatorname{Im}(1+\mathrm iy)^{\beta-2}>0.
 \] 
 By strict convexity, \(g(3y)>3g(y)\) for \(y>0\). Consequently, for \(r=x+\mathrm iy\) with \(x,y>0\),
 \[
 \begin{aligned}
 	4\operatorname{Im}A_\beta(r)
 	&=G_{3y}(1+3x)-3G_y(1-x)\\
 	&\ge G_{3y}(1)-3G_y(1)\\
 	&=g(3y)-3g(y)>0.
 \end{aligned}
 \] 
 Since the principal square root maps the upper half-plane into the first quadrant, \(A_\beta(\sqrt z)\) lies in the upper half-plane whenever \(\operatorname{Im}z>0\). Thus, taking the principal branch of the logarithm, the function \(f(z)\coloneqq\ln A_\beta(\sqrt z)\) is analytic in the upper half-plane and satisfies \(0<\operatorname{Im}f(z)<\pi\).  Let \(\theta(t)\coloneqq \operatorname{Im}f(t+\mathrm i0)\) denote its almost-everywhere boundary imaginary part. Since \(f\) is real-valued on \((0,1)\), \(\theta(t)=0\) for \(t\in(0,1)\).
 Furthermore, as \(r\to0\),
 \[
 A_\beta(r)
 =1+\frac32\beta(\beta-1)r^2+O(r^3).
 \]
Thus, \(\theta(t)=O(|t|^{3/2})\) as \(t\uparrow0\). As \(t\downarrow1\) from above, the imaginary part of \(A_\beta(\sqrt{t+\mathrm i0})\) arises from the term \((1-\sqrt{t+\mathrm i0})^\beta\), while its real part has a strictly positive limit, so \(\theta(t)=O((t-1)^\beta)\). Since \(\operatorname{Im}f\) is bounded and harmonic in the upper\,\,half-plane, the Poisson formula gives
\[
\operatorname{Im}f(z)
=\frac1\pi\int_{\mathbb R}
\frac{\operatorname{Im}z}{|t-z|^2}\theta(t)\,\mathrm dt,
\qquad \operatorname{Im}z>0.
\] 
Since \(\operatorname{Im} ((t-z)^{-1})
= \operatorname{Im}z/|t-z|^2 \),  and   two analytic functions with the same imaginary part differ only by a real constant,  
\begin{equation}
f(z)
=C+\frac1\pi\int_{\mathbb R}
\left(\frac1{t-z}-\frac{t}{1+t^2}\right)
\theta(t)\,\mathrm dt.
\label{C.3}
\end{equation} 
Here \(C\in\mathbb R\), and the subtraction term makes the integrand \(O(|t|^{-2})\) as \(|t|\to\infty\), ensuring locally uniform convergence in the upper half-plane. To apply the   interpolation operator \(\mathcal H\) to \eqref{C.3}, note that \(\theta(t)=0\) on \((0,1)\) and, uniformly for \(x\in[0,1]\),
\[
\frac{\theta(t)}{|t-x|^2}
\le
\begin{cases}
	\displaystyle\frac{\theta(t)}{t^2}
	=O(|t|^{-1/2}),&t\uparrow0,\\[6pt]
	\displaystyle\frac{\theta(t)}{(t-1)^2}
	=O((t-1)^{\beta-2}),&t\downarrow1.
\end{cases}
\] 
Since \(\beta>1\) and \(\theta\) is bounded, these bounds ensure integrability. Thus, by dominated convergence, \eqref{C.3} extends to \([0,1]\) and can be differentiated under the integral, with one-sided derivatives at the endpoints. For \(t\in\mathbb R\setminus[0,1]\), direct computation gives
 \[
 \frac1{t-z}
 -\mathcal H[(t-\cdot)^{-1}](z)
 =
 \frac{z(1-z)^2}{t(t-1)^2(t-z)}.
 \] 
 Applying this identity to \(f_\eta(z)=f(\eta z)\) in \eqref{C.3} and using the linearity of \(\mathcal H\), we obtain
\begin{equation}
 J_{f_\eta}(z)
=
\frac1\pi\int_{\mathbb R\setminus[0,1]}
\frac{\eta^3\theta(t)}
{t(t-\eta)^2(t-\eta z)}
\,\mathrm dt.
\label{C.4}
\end{equation}
 The kernel in \eqref{C.4} is positive for \(0<z<1\) and \(0<\eta\le1\). Its second derivative with respect to \(z\) is
 \[
 \frac{2\eta^5}
 {t(t-\eta)^2(t-\eta z)^3}>0.
 \] 
 Thus, the kernel is convex in \(z\). Since \(\theta(t)\ge0\), integration preserves convexity, so \(J_{f_\eta}(z)\) is convex in \(z\).
 Finally, writing the kernel as
 \[
 \frac{\eta^3}
 {t(t-\eta)^2(t-\eta z)}
 =
 \frac1{t(t/\eta-1)^2(t/\eta-z)},
 \] 
 we see that it is nondecreasing in \(\eta\) for \(t>1\). For \(t<0\), the same conclusion follows by writing it as
 \[
 \frac1{|t|(|t|/\eta+1)^2(|t|/\eta+z)}.
 \] 
 Thus, \(J_{f_\eta}(z)\) is nondecreasing in \(\eta\), completing the proof.
 \end{proof}
 
 \begin{proof}[Proof of Lemma VI.3]
Throughout the proof, let \((p,\beta)=(p_\star,\beta_\star)\) and \(\alpha=1/\beta\). Define
\begin{equation}
A =(1-p)^\alpha,\qquad B=(p/3)^\alpha,\qquad c =\frac{B}{A-B},\qquad
\gamma =\frac{A-B}{A+3B}
=\frac1{1+4c},\qquad \eta=\gamma^2. 
\label{D.1}
\end{equation}
As verified in Appendix IV-C, the parameter bounds in \eqref{VI.9} imply
\begin{equation}
\beta<\frac{11}{7},\qquad
w_0>\frac9{32},\qquad
c>\frac4{21},\qquad
\eta<\frac13,\qquad d>0,
\label{D.2}
\end{equation}
where \(d=\beta/4-(\beta-1)\ln 2\) is defined in Lemma \ref{lem:interpolation_remainder}. In particular, the conditions of Lemma \ref{lem:fixed_second_moment} are satisfied with \(w=w_0\), since \(\beta<11/7<27/17\) and
\[
(1+3c)^{-(3-\beta/9)}
<
\left(\frac7{11}\right)^{31/11}
<
\frac9{32}
<w_0.
\] 
In the following, we first reduce the norm comparison to a scalar inequality using Lemma \ref{lem:fixed_second_moment}, and then establish the resulting inequality using Lemma \ref{lem:interpolation_remainder}.

By homogeneity, it suffices to establish \eqref{VI.7} for probability distributions \(x\) on \(G\). Since \(P_p^\alpha\) takes the value \(A\) at \(0\in G\) and \(B\) elsewhere, \((x*P_p^\alpha)(e)=B+(A-B)x(e)\) for \(e\in G\).  Moreover, \(\|\Pi_Gx\|_\beta=1\). Multiplying \eqref{VI.7} by \(\beta\ln2\) and using the distribution of \(W_p\) in \eqref{VI.4}, we see that \eqref{VI.7} is equivalent to \(\mathcal N(x)\ge0\), where
\begin{equation}
\mathcal N(x)\coloneqq 
w_0\ln\sum_{e\in G}x(e)^\beta +w_1\sum_{v\in G\setminus\{0\}}
\ln\sum_{a\in G/U_v}(\Pi_{U_v}x)(a)^\beta -\ln\sum_{e\in G}[B+(A-B)x(e)]^\beta. 
\label{D.3}
\end{equation} 
For each \(v\in G\setminus\{0\}\), let
\[
a_v\coloneqq\sum_{e\in G}x(e)(-1)^{[v,e]}.
\] 
Since the character \(e\mapsto(-1)^{[v,e]}\) has kernel \(U_v\), the quotient distribution \(\Pi_{U_v}x\) has masses \((1+a_v)/2\) and \((1-a_v)/2\). By Parseval's identity,
\begin{equation}
z\coloneqq\frac13\sum_{v\in G\setminus\{0\}}a_v^2
=\frac{4\sum_{e\in G}x(e)^2-1}{3}
\in[0,1].
\label{D.4}
\end{equation}
For \(s\in[0,1]\), define
\[
L_s(x)\coloneqq
\frac14\sum_{e\in G}
[1+s(4x(e)-1)]^\beta.
\] 
By the above definitions,
\[
\begin{aligned}
	\sum_{e\in G}x(e)^\beta
	&=4^{1-\beta}L_1(x),\\
	\sum_{e\in G}[B+(A-B)x(e)]^\beta
	&=4^{1-\beta}(A+3B)^\beta L_\gamma(x),\\
	\sum_{a\in G/U_v}(\Pi_{U_v}x)(a)^\beta
	&=2^{1-\beta}\exp(b_\beta(a_v^2)).
\end{aligned}
\] 
Substituting these identities into \eqref{D.3} and using \(2w_0+3w_1=H_p\) and \(\beta\ln(A+3B)
=(\beta-1)H_\alpha(P_p)\ln2\),
we obtain
\[ 
	\mathcal N(x)
	= (\beta-1)[2-H_p-H_\alpha(P_p)]\ln2 +w_0\ln L_1(x)-\ln L_\gamma(x) +w_1\sum_{v\in G\setminus\{0\}}b_\beta(a_v^2). 
\] 
The first term vanishes by the first equation in \eqref{VI.2}. Thus,
\begin{equation}
\mathcal N(x)
= w_0\ln L_1(x)-\ln L_\gamma(x) +w_1\sum_{v\in G\setminus\{0\}}b_\beta(a_v^2). 
\label{D.5}
\end{equation}
Since \(1+\gamma(4x(e)-1)=4\gamma(x(e)+c)\), the first two terms   can be written, up to an additive constant independent of \(x\), as
\[
w_0\ln\sum_{e\in G}x(e)^\beta
-\ln\sum_{e\in G}(x(e)+c)^\beta.
\] 
At fixed \(z\), the value of \(\sum_e x(e)^2\) is fixed by \eqref{D.4}. By Lemma \ref{lem:fixed_second_moment}, this expression is minimized at
\[
x_{\sqrt z}
=\frac14(1+3\sqrt z,1-\sqrt z,1-\sqrt z,1-\sqrt z).
\] 
Since
\[ 
	L_s(x_{\sqrt z}) =\frac{(1+3s\sqrt z)^\beta+3(1-s\sqrt z)^\beta}{4} =\exp(f_\beta(s^2z)), 
\] 
it follows that
\begin{equation}
\begin{aligned}
	w_0\ln L_1(x)-\ln L_\gamma(x) & \ge
	w_0\ln L_1(x_{\sqrt z})-\ln L_\gamma(x_{\sqrt z})\\
	& =
	w_0f_\beta(z)-f_\beta(\eta z).
\end{aligned}
\label{D.6}
\end{equation} 
To bound the remaining terms in \eqref{D.5}, recall from Lemma \ref{lem:interpolation_remainder} that \(b_\beta(a_v^2)\ge\ell a_v^2+da_v^4\). Since \(d>0\), by the Cauchy–Schwarz inequality,
\[
\begin{aligned}
	\sum_{v\in G\setminus\{0\}}b_\beta(a_v^2)
	&\ge\ell\sum_{v\in G\setminus\{0\}}a_v^2
	+d\sum_{v\in G\setminus\{0\}}a_v^4\\
	&\ge\ell\sum_{v\in G\setminus\{0\}}a_v^2
	+\frac d3\left(\sum_{v\in G\setminus\{0\}}a_v^2\right)^2\\
	&=3(\ell z+dz^2).
\end{aligned}
\] 
Together with \eqref{D.5}, \eqref{D.6}, and \(w_1\ge0\), this gives
\begin{equation}
\mathcal N(x)
\ge\Phi(z)\coloneqq 
w_0f_\beta(z)-f_\beta(\eta z) +3w_1(\ell z+dz^2). 
\label{D.7}
\end{equation}
It therefore suffices to establish \(\Phi(z)\ge0\) for every \(z\in[0,1]\). We first establish
\begin{equation}
\Phi(0)=\Phi(1)=\Phi'(1)=0.
\label{D.8}
\end{equation}
Since \(f_\beta(0)=0\), we   have \(\Phi(0)=0\). For \(x=\delta_0\), we have \(a_v=1\) for every \(v\in G\setminus\{0\}\), and thus \(z=1\). Moreover,\,\,\(b_\beta(1)=\ell+d\). Thus, using \eqref{D.5} and \(A^\beta+3B^\beta=1\),
\[
\begin{aligned}
	\Phi(1)
	&=w_0f_\beta(1)-f_\beta(\eta)+3w_1(\ell+d)\\
	&=\mathcal N(\delta_0)\\
	&=-\ln(A^\beta+3B^\beta)=0.
\end{aligned}
\] 
It remains to establish \(\Phi'(1)=0\). By the definition of \(f_\beta\),
\[
f_\beta'(z)
=
\frac{3\beta}{2\sqrt z}
\frac{
	(1+3\sqrt z)^{\beta-1}-(1-\sqrt z)^{\beta-1}
}{
	(1+3\sqrt z)^\beta+3(1-\sqrt z)^\beta
}.
\] 
In particular, \(f_\beta'(1^-)=3\beta/8\). Moreover, using \(1+3\gamma= 4A/(A+3B) \), \(1-\gamma= 4B/(A+3B) \) 
and \(A^\beta+3B^\beta=1\), we obtain
\[
\begin{aligned}
	\eta f_\beta'(\eta)
	&=\frac{3\beta}{8}
	(A-B)(A^{\beta-1}-B^{\beta-1})\\
	&=\frac{3\beta}{8}
	(1-2B^\beta-AB^{\beta-1}-BA^{\beta-1})\\
	&=\frac{3\beta}{8}[1-Z_\alpha(p)].
\end{aligned}
\] 
Since \(\ell+2d=\beta/4\) and \(w_0+2w_1=h_p\),
\[
\begin{aligned}
	\Phi'(1)
	&=w_0f_\beta'(1)-\eta f_\beta'(\eta)
	+3w_1(\ell+2d)\\
	&=\frac{3\beta}{8}
	[w_0+2w_1-1+Z_\alpha(p)]\\
	&=\frac{3\beta}{8}[h_p+Z_\alpha(p)-1]\\
	&=0,
\end{aligned}
\] 
where the last equality follows from the second equation in \eqref{VI.2}. This establishes \eqref{D.8}. By \eqref{D.8} and the definition of \(\mathcal H\), we have \(\mathcal H\Phi=0\). For convenience, write \(\varphi\coloneqq f_\beta\) and \(\varphi_\eta(z)\coloneqq\varphi(\eta z)\). Since \(\mathcal H\) is linear and preserves quadratic polynomials, it follows from \eqref{D.7} that
\begin{equation}
\begin{aligned}
	\Phi(z)
	&=\Phi(z)-\mathcal H\Phi(z)\\
	&=w_0[\varphi(z)-\mathcal H\varphi(z)]
	-[\varphi_\eta(z)-\mathcal H\varphi_\eta(z)]\\
	&=z(1-z)^2
	[w_0J_\varphi(z)-J_{\varphi_\eta}(z)].
\end{aligned}
\label{D.9}
\end{equation} 
By the convexity of \(J_\varphi\) established in Lemma \ref{lem:interpolation_remainder},
\begin{equation}
J_\varphi(z) \ge J_\varphi(1/2)
+(z-1/2)J_\varphi'(1/2) =(1-z)T_0+zT_1, 
\label{D.10}
\end{equation}
where
\[
\begin{aligned}
	T_0&\coloneqq J_\varphi(1/2)-\frac12J_\varphi'(1/2),\\
	T_1&\coloneqq J_\varphi(1/2)+\frac12J_\varphi'(1/2).
\end{aligned}
\] 
Using the definition of \(\mathcal H\) and \eqref{C.1}, the two quantities can be expressed as
\begin{equation}
\begin{aligned}
	T_0&=4[\varphi(1)-\varphi'(1/2)],\\
	T_1&=16[\varphi(1/2)-\varphi(1)] +4[\varphi'(1/2)+\varphi'(1)].
\end{aligned}
\label{D.11}
\end{equation} 
On the other hand, since \(\eta<1/3\), by the monotonicity and convexity established in Lemma \ref{lem:interpolation_remainder},
\begin{equation}
\begin{aligned}
	J_{\varphi_\eta}(z) \le J_{\varphi_{1/3}}(z) \le(1-z)J_{\varphi_{1/3}}(0)
	+zJ_{\varphi_{1/3}}(1).
\end{aligned}
\label{D.12}
\end{equation}
Here the endpoint values are understood as limits. Both are finite, since \(\varphi_{1/3}\) is continuously differentiable at zero and twice continuously differentiable near one. By \eqref{C.1},
\begin{equation}
\begin{aligned}
	J_{\varphi_{1/3}}(0)
	&=\frac13\varphi'(0)-2\varphi(1/3)
	+\frac13\varphi'(1/3),\\
	J_{\varphi_{1/3}}(1)
	&=\frac1{18}\varphi''(1/3)
	-\frac13\varphi'(1/3)+\varphi(1/3).
\end{aligned}
\label{D.13}
\end{equation}
As verified in Appendix IV-C, throughout the order interval in \eqref{VI.9}, we have
\begin{equation}
T_0,T_1>\frac{19}{100},
\qquad
J_{\varphi_{1/3}}(0),J_{\varphi_{1/3}}(1)
<\frac1{20}.
\label{D.14}
\end{equation} 
Thus, by \eqref{D.10},  \eqref{D.12}, and \eqref{D.14},
\[
J_\varphi(z)>\frac{19}{100},
\qquad
J_{\varphi_\eta}(z)<\frac1{20},
\qquad z\in(0,1).
\] 
Since \(w_0>9/32\),  \(w_0J_\varphi(z)-J_{\varphi_\eta}(z)
>\frac9{32}\cdot\frac{19}{100}-\frac1{20} =\frac{11}{3200}>0\).
So by \eqref{D.9}, \(\Phi(z)>0\)\,\,for \(z\in(0,1)\).
Together\,\,with\,\,\(\Phi(0)=\Phi(1)=0\) and \eqref{D.7}, this yields \(\mathcal N(x)\ge\Phi(z)\ge0\)
for every probability distribution \(x\) on \(G\). This completes the proof.
 \end{proof}
 \subsection{Verification of the parameter bounds}
 We establish the existence of the parameter pair in \eqref{VI.2}, its enclosure \eqref{VI.9}, and the parameter bounds \eqref{D.2} and \eqref{D.14} used in the proof of Lemma VI.3. All numerical bounds below are obtained by rational interval arithmetic using the following elementary estimates. For \(x\in[1,2]\), let \(s=(x-1)/(x+1)\). The power series for \(\operatorname{arctanh}\) gives
\begin{equation}
 0\le
\ln x-2\sum_{j=0}^{15}\frac{s^{2j+1}}{2j+1}
\le
\frac{2s^{33}}{33(1-s^2)}.
\label{E.1}
\end{equation}
 Similarly, for \(v\in[0,1/2]\), the power series for the exponential function gives
\begin{equation}
 0\le
e^v-\sum_{j=0}^{14}\frac{v^j}{j!}
\le
\frac{v^{15}}{15!(1-v/16)}.
\label{E.2}
\end{equation} 
 For general positive arguments, logarithms are evaluated using \eqref{E.1} after scaling their arguments by powers of \(2\).\,\,Exponentials are evaluated using \eqref{E.2}, together with repeated squaring and reciprocation. Real powers are evaluated by \(x^a=\exp(a\ln x)\). Logarithms and exponentials of intervals are bounded by evaluating their lower and upper endpoints, using their monotonicity. Square roots are bounded by squaring rational endpoints. All the resulting intervals contain the exact values of the corresponding quantities.
 \subsubsection{Existence and enclosure of the parameter pair}
 Set
 \[ 
 	p_L =0.146394,\qquad p_U=0.146395,\qquad
 	\beta_L =1.56409,\qquad
 	\beta_M=1.56411,\qquad
 	\beta_U=1.56413. 
 \] 
 To evaluate \(F(p,\beta)\) and \(J(p,\beta)\) defined in the proof of Theorem VI.1, put \(R= 3(1-p)/p\) and \(Q=R^{1/\beta}\). Since \(P_p=(R,1,1,1)/(R+3)\), we have
 \[
 \begin{aligned}
 	H_p\ln2
 	&=\ln(R+3)-\frac{R}{R+3}\ln R,\\
 	h_p\ln2
 	&=\ln(R+3)-\frac{R+1}{R+3}\ln(R+1) -\frac{2}{R+3}\ln2,\\
 	(\beta-1)H_{1/\beta}(P_p)\ln2
 	&=\beta\ln(Q+3)-\ln(R+3),\\
 	Z_{1/\beta}(p)
 	&=\frac{2+Q+R/Q}{R+3}.
 \end{aligned}
 \] 
 For convenience, define \(U(p,\beta)\coloneqq (\beta-1)(\ln2)F(p,\beta)\) and \(V(p,\beta)\coloneqq(\ln2)J(p,\beta)\). Evaluating the two functions using \eqref{E.1} and \eqref{E.2}, we obtain
 \[
 \begin{aligned}
 	10^6U(p_L,\beta_M)&\in(-2,-1),\qquad 10^6V(p_L,\beta_M) \in(1,2),\\
 	10^6U(p_U,\beta_M)&\in(1,2),\qquad \,\,\,\,\,\,\,\,\,10^6V(p_U,\beta_M) \in(-2,-1),\\
 	10^6U(p_U,\beta_L)&\in(-3,-2),\qquad\,\, 10^6U(p_L,\beta_U) \in(1,2).
 \end{aligned}
 \] 
 Consequently,
\begin{equation}
\begin{aligned}
	F(p_L,\beta_M)&<0,
	&J(p_L,\beta_M)&>0,\\
	F(p_U,\beta_M)&>0,
	&J(p_U,\beta_M)&<0,\\
	F(p_U,\beta_L)&<0,
	&F(p_L,\beta_U)&>0.
\end{aligned}
\label{E.3}
\end{equation}
 By the monotonicity of \(F\) in \(p\), for every \(p\in[p_L,p_U]\),
 \[
 \begin{aligned}
 	F(p,\beta_L)&\le F(p_U,\beta_L)<0,\\
 	F(p,\beta_U)&\ge F(p_L,\beta_U)>0.
 \end{aligned}
 \] 
 Since \(F\) is continuous and strictly increasing in \(\beta\), there exists a unique \(\beta(p)\in(\beta_L,\beta_U)\) such that \(F(p,\beta(p))=0\). Moreover, by the continuity of \(F\) and the uniqueness of this zero, \(\beta(p)\) is continuous in \(p\). Since \(F(p_L,\beta_M)<0<F(p_U,\beta_M)\) and \(F\)\,\,is strictly increasing in \(\beta\), we have  \(\beta(p_U)<\beta_M<\beta(p_L)\). 
 Since \(J\) is strictly increasing in \(\beta\), it follows that
 \[
 \begin{aligned}
 	J(p_L,\beta(p_L))
 	&>J(p_L,\beta_M)>0,\\
 	J(p_U,\beta(p_U))
 	&<J(p_U,\beta_M)<0.
 \end{aligned}
 \] 
 Thus, by the intermediate value theorem, there exists \(p_\star\in(p_L,p_U)\) such that \(J(p_\star,\beta(p_\star))=0\). Setting \(\beta_\star=\beta(p_\star)\), we have \(F(p_\star,\beta_\star)=J(p_\star,\beta_\star)=0\)    with \(p_L<p_\star<p_U\) and \(\beta_L<\beta_\star<\beta_U\). This establishes the existence of the parameter pair in \eqref{VI.2} and the enclosure \eqref{VI.9}.
 
\subsubsection{Verification of \eqref{D.2}}
 Throughout this part, let \(p\in[p_L,p_U]\) and \(\beta\in[\beta_L,\beta_U]\). As shown in the proof of Lemma VI.2, \(w_0(p)=2H_p-3h_p\) is increasing in \(p\). Evaluating \(w_0(p_L)\) using \eqref{E.1}, we obtain
 \[
 w_0(p)\ge w_0(p_L)
 >\frac{281557}{10^6}>\frac9{32}.
 \] 
 Moreover, since \(Q=[3(1-p)/p]^{1/\beta}\) is decreasing in both \(p\) and \(\beta\) over the above parameter ranges, \eqref{E.1} and \eqref{E.2} give
 \[
 Q
 \le\left(\frac{3(1-p_L)}{p_L}\right)^{1/\beta_L}
 <\frac{6231878}{10^6}
 <\frac{25}{4}.
 \] 
 Consequently, by \eqref{D.1}, \(c= 1/(Q-1)> 4/21 \), and hence
 \[
 \eta=(1+4c)^{-2}
 <\left(\frac{21}{37}\right)^2
 <\frac13.
 \] 
 Finally, since \(d=\beta/4-(\beta-1)\ln2\) is decreasing in \(\beta\), by \eqref{E.1},
 \[ 
 	d \ge\frac{\beta_U}{4}-(\beta_U-1)\ln2 >\frac{738}{10^8}>0. 
 \] 
 Together with \(\beta\le\beta_U<11/7\), these inequalities establish \eqref{D.2}. Note that \(3-\beta/9>31/11\) and \(7^{31}32^{11}<11^{31}9^{11}\). Thus,
 \[
 (1+3c)^{-(3-\beta/9)}
 <
 \left(\frac7{11}\right)^{31/11}
 <
 \frac9{32}
 <w_0,
 \] 
 which verifies the parameter condition required by Lemma \ref{lem:fixed_second_moment}.
 \subsubsection{Verification of \eqref{D.14}}
 Recall from \eqref{D.11} and \eqref{D.13} that \(T_0,T_1\) and the two endpoint values of \(J_{\varphi_{1/3}}\) are expressed in terms of \(\varphi=f_\beta\) and its derivatives at \(z=0,1/3,1/2,1\). By direct expansion and differentiation,
 \[ 
 	\varphi'(0) =\frac32\beta(\beta-1),\qquad
 	\varphi(1) =2(\beta-1)\ln2,\qquad
 	\varphi'(1^-) =\frac{3\beta}{8}. 
 \] 
 For the remaining quantities, recall that \(\varphi(z)=\ln A_\beta(\sqrt z)\), where \(A_\beta(r)= \frac{1}{4}[(1+3r)^\beta+3(1-r)^\beta]\).
 Thus, for \(r=\sqrt z\in(0,1)\),
 \[
 \begin{aligned}
 	\varphi'(z)
 	&=\frac{A_\beta'(r)}{2rA_\beta(r)},\\
 	\varphi''(z)
 	&=\frac1{4r^2}
 	\left[
 	\frac{A_\beta''(r)}{A_\beta(r)}
 	-\left(\frac{A_\beta'(r)}{A_\beta(r)}\right)^2
 	\right] -\frac{A_\beta'(r)}{4r^3A_\beta(r)},
 \end{aligned}
 \] 
 where
 \[
 \begin{aligned}
 	A_\beta'(r)
 	&=\frac{3\beta}{4}
 	\left[(1+3r)^{\beta-1}-(1-r)^{\beta-1}\right],\\
 	A_\beta''(r)
 	&=\frac{3\beta(\beta-1)}4 \cdot
 	\left[3(1+3r)^{\beta-2}+(1-r)^{\beta-2}\right].
 \end{aligned}
 \] 
 Evaluating these expressions at \(z=1/2\) and \(z=1/3\) using \eqref{E.1} and \eqref{E.2}, with \(\beta\) ranging over the entire interval \([\beta_L,\beta_U]\), and substituting the resulting interval bounds into \eqref{D.11} and \eqref{D.13}, we obtain
 \[ 
 	T_0 >\frac{19}{100},\qquad
 	T_1>\frac{19}{100},\qquad
 	J_{\varphi_{1/3}}(0) <\frac1{20},\qquad
 	J_{\varphi_{1/3}}(1)<\frac1{20}. 
 \] 
 This establishes \eqref{D.14} and completes the verification of the parameter bounds. 
}
\section*{Acknowledgment}
We used GPT Astra 6.2 (OpenAI) to assist in deriving, simplifying,
and checking technical proofs in Sections III--VI and
Appendices I--IV, and in improving the exposition of the
manuscript. We independently reviewed all AI-generated
content and take full responsibility for its correctness.
\bibliographystyle{IEEEtran}
\bibliography{IEEEabrv,my_ref}
\end{document}